\documentclass[
reprint,
nofootinbib,
amsmath,amssymb,
aps,
prd,
floatfix,
]{revtex4-2}

\usepackage[caption=false]{subfig}
\usepackage{graphicx}
\usepackage{bm}
\usepackage{booktabs}
\usepackage[breaklinks,colorlinks]{hyperref}
\hypersetup{urlcolor=blue,citecolor=blue,linkcolor=blue}

\newcommand{\hf}{_{\mathrm{HF}}}
\newcommand{\vsm}{v_{\mathrm{SM}}}
\newcommand{\dd}{\mathrm{d}}
\newcommand{\ii}{\mathrm{i}}
\newcommand{\Id}{\mathbb{I}_2}

\begin{document}

\title{Dumbbells in the two-Higgs-doublet model}

\author{Zain K. Arif}
\email{muhammad.kashifarif@student.manchester.ac.uk}
\author{Richard A. Battye}
\email{richard.battye@manchester.ac.uk}
\author{Steven J. Cotterill}
\email{steven.cotterill@manchester.ac.uk}
\author{James Martello-Gallagher}
\email{james.martello-gallagher@postgrad.manchester.ac.uk}
\author{Adam K. Thomasson}
\email{adam.thomasson@manchester.ac.uk}
\affiliation{Department of Physics and Astronomy, The University of Manchester, Manchester, United Kingdom}
\date{\today}

\begin{abstract}
We study monopole--antimonopole pairs, or dumbbells, in the two-Higgs-doublet model with an $\mathrm{SO}(3)\hf$-symmetric scalar potential. Using isolated monopole solutions, we construct a dumbbell ansatz parametrised by the separation $d$ and independent twists in the Higgs-family and weak sectors, $\gamma_H$ and $\gamma_W$. We identify distinctly different behaviour in the global and gauged versions of the model. Global configurations exhibit examples of attractive, repulsive, and static evolution over the simulated interval, with minimal twist evolution. Gauging the weak sector permits appreciable weak-twist evolution while retaining both repulsive and attractive behaviour. With both sectors gauged, the pairs reorient towards a preferred region represented by approximately opposite twists and ultimately contract, although the initial evolution can still be repulsive. We interpret these dynamics using the static energy landscape of our ansatz and analytic expressions for the leading contributions, providing a qualitative explanation for the observed evolution.
\end{abstract}

\maketitle

\section{Introduction}\label{sec:introduction}

Topological defects can form during symmetry-breaking phase transitions in the Early Universe if the vacuum manifold has non-trivial homotopy groups~\cite{Kibble_1976,vilenkin2000cosmic3}. Monopoles are a class of defect associated with a non-trivial second homotopy group,  and occur in both global and gauge field theories. The existence of regular magnetic monopoles in spontaneously broken non-Abelian gauge theories was first established by 't~Hooft and Polyakov~\cite{tHooft1974,Polyakov1974}. Their possible formation in Grand Unified Theories played a major role in motivating the introduction of an inflationary period to the standard cosmology, which could dilute a primordial monopole population~\cite{GuthInflation}. The topology which protects an individual monopole, however, does not prevent a monopole and antimonopole, with zero total charge, from annihilating. The interaction between the two defects and the internal structure of the pair then become intrinsic to the dynamics.

The electroweak theory provides a familiar example of such a composite configuration. Although the usual electroweak vacuum manifold has $\pi_2(S^3)=0$, Nambu identified configurations in which a monopole and antimonopole are connected by a string of $Z$ flux~\cite{NAMBU1977505}, which are commonly referred to as electroweak dumbbells. Simulations of a generalised electroweak model have shown that such segments can shrink under string tension or join to form longer segments through interactions between neighbouring monopoles and antimonopoles~\cite{Urrestilla2002}. Persistent networks were found within a restricted region of parameter space, away from the measured electroweak parameters, demonstrating that their persistence depends on the couplings as well as the initial configuration.

The interaction energy of a monopole--antimonopole pair can depend on both separation and relative twist, as studied in the adjoint Higgs model~\cite{Saurabh_2017}. In studies of electroweak dumbbells, a relative twist was found to change the magnetic structure and subsequent annihilation~\cite{PatelStructure,Patel2024}, demonstrating that separation alone is insufficient to characterise these configurations. At the physical electroweak parameters, untwisted dumbbells decay rapidly, while maximally twisted configurations collapse into a sphaleron-like intermediate state before eventually decaying into radiation~\cite{Patel2024,KlinkhamerManton1984}. The initial twist therefore affects both the lifetime and the decay channel. The annihilation also produces electromagnetic  (EM) fields whose magnetic energy and helicity depend on the initial twist, a connection which could be relevant to the generation of primordial magnetic fields~\cite{Patel2024,Copi_2008}.

The two-Higgs-doublet model (2HDM) extends the Standard Model (SM) scalar sector by adding a second complex Higgs doublet; for a review see ref.~\cite{branco2012theory}. Restrictions on its scalar potential can give rise to additional Higgs-family (HF) or generalised CP symmetries, with different symmetry-breaking patterns supporting domain walls, strings and monopoles~\cite{battye2011vacuum,battye2021simulations, p1sq-38cc, eto2018non, Eto_2020}. Here, we consider the $\mathrm{SO}(3)\hf$-symmetric potential, the breaking of which supports monopoles whose structure is described using Higgs bilinears. Isolated global monopole solutions have been identified in this model~\cite{globalmonopoles}, along with their finite energy, gauged, counterparts~\cite{hopffibration}, which have a non-zero EM magnetic flux through infinity. This is in contrast to the SM, where regular finite-energy isolated monopoles carrying non-zero asymptotic electromagnetic magnetic charge are excluded (see, for example, ref.~\cite{battye2026hopffibrationmonopolesstandard}).

An important feature of monopoles in the 2HDM is that the Higgs-family and weak orientations both wind around the core, which eliminates the need for a Z-string to emanate from one of the poles. Such a pair can carry two independent relative twists and there is no string tension to pull them together. Equal and unequal twists need not have the same energetic or dynamical behaviour, and gauging the two sectors changes the balance between scalar gradient and magnetic energy. This makes the model a useful setting in which to investigate the dynamics of monopole--antimonopole pairs, and which degrees of freedom are needed to describe their evolution.

In this work we construct a family of dumbbell configurations parametrised by the separation, $d$, and the two twists $\gamma_H$ and $\gamma_W$. We first introduce the gauged ansatz, with the compensating fields determined by the scalar winding such that the long-range scalar gradient energy is screened. We also discuss the global and partially gauged cases as restrictions of the same construction. We then investigate the evolution of these configurations from rest, comparing their separation and twist evolutions across the different theories, including the occurrence of long-lived configurations. We use static energy landscapes and analytic estimates for the scalar gradient and magnetic contributions to interpret the observed behaviour. These identify energetic preferences within the ansatz and provide a phenomenological explanation of the observed separation and twist evolution.

The remainder of this article is organised as follows. In Sec.~\ref{sec:model} we summarise the model, its conventions and the isolated monopole solutions, for which we also demonstrate the dynamical persistence for the first time. The dumbbell ansatz is constructed in Sec.~\ref{sec:ansatz}. Its dynamical evolution is discussed in Sec.~\ref{sec:dynamics}, including the preferred dynamical channel, long-lived configurations and the phenomenological relevance of an extension to the discussed electroweak-only case. Section~\ref{sec:energy-landscapes} examines the energy landscapes of the ansatz and their relation to the observed dynamics. We compare shell energies in the global and electroweak-only theories, then examine the finite energy landscape and its leading analytic contributions in the fully gauged theory. In Sec.~\ref{sec:conclusions} we summarise our results and outline directions for further work, including network evolution, softly broken Higgs-family symmetries and the possible production of primordial magnetic fields.

\section{Monopoles in the 2HDM}\label{sec:model}

\subsection{\texorpdfstring{The $\mathrm{SO}(3)\hf$-symmetric model}{The SO(3)HF-symmetric model}}

We consider the bosonic sector of the 2HDM, with two complex weak doublets, $\Phi_1$ and $\Phi_2$, which we often represent  in the quartet $\Phi^T=(\Phi_1^T,\Phi_2^T)$. The Lagrangian density is given by
\begin{equation}\label{eq:lagrangian}
 \begin{split}
 \mathcal L=&(D_\mu\Phi)^\dagger D^\mu\Phi-V(\Phi) -\frac14 W_{\mu\nu}^aW^{a\mu\nu}\\
 &-\frac14 Y_{\mu\nu}Y^{\mu\nu}-\frac14 V_{\mu\nu}^aV^{a\mu\nu}\,,
 \end{split}
\end{equation}
where $W_\mu^a$ and $Y_\mu$ are the weak and hypercharge gauge fields, and $V_\mu^a$ gauges the additional Higgs-family symmetry. The covariant derivative takes the form
\begin{equation}\label{eq:covariant-derivative}
 \begin{split}
 D_\mu={}&\mathbb I_4\partial_\mu +\frac{\ii g}{2}(\Id\otimes\sigma^a)W_\mu^a  +\frac{\ii g'}{2}\mathbb I_4Y_\mu\\
 &+\frac{\ii g''}{2}(\sigma^a\otimes\Id)V_\mu^a\,,
 \end{split}
\end{equation}
where $\sigma^a$ are the Pauli matrices and $\Id=\sigma^0$ is the $2\times 2$ identity matrix. This sign convention gives
\begin{equation}\label{eq:field-strengths}
 \begin{split}
 W_{\mu\nu}^a&=\partial_\mu W_\nu^a-\partial_\nu W_\mu^a -g\epsilon^{abc}W_\mu^bW_\nu^c\,,\\
 V_{\mu\nu}^a&=\partial_\mu V_\nu^a-\partial_\nu V_\mu^a -g''\epsilon^{abc}V_\mu^bV_\nu^c\,,\\
 Y_{\mu\nu}&=\partial_\mu Y_\nu-\partial_\nu Y_\mu\,.
 \end{split}
\end{equation}

The Higgs-family symmetry is represented on the doublets by an $\mathrm{SU}(2)\hf$ matrix, while its adjoint action on the family bilinears is an $\mathrm{SO}(3)\hf$ rotation~\cite{battye2011vacuum,globalmonopoles}. The potential takes the form
\begin{equation}\label{eq:potential}
 \begin{split}
 V(\Phi)=&-\mu^2 (|\Phi_1|^2+|\Phi_2|^2)+\lambda_1(|\Phi_1|^2+|\Phi_2|^2)^2\\
 & -\lambda_4 (|\Phi_1|^2|\Phi_2|^2-|\Phi_1^\dagger\Phi_2|^2)+V_0\,,
\end{split}
\end{equation}
with $\mu^2>0$, $\lambda_1>0$ and $\lambda_4<0$. The neutral vacuum satisfies $|\Phi_1|^2|\Phi_2|^2-|\Phi_1^\dagger\Phi_2|^2=0$, which is a necessary condition for retaining an unbroken electromagnetic symmetry in the 2HDM, and $|\Phi_1|^2+|\Phi_2|^2=\vsm^2/2$, where
\begin{equation}\label{eq:mass-parameters}
 \vsm^2=\frac{\mu^2}{\lambda_1}\,,\qquad
 M_h^2=2\mu^2\,,\qquad
 M_{H^\pm}^2=-\frac{\lambda_4\vsm^2}{2}\,.
\end{equation}
The masses $M_h$ and $M_{H\pm}$ correspond to the observed Higgs boson and the additional charged Higgs masses respectively. The exact family symmetry fixes the remaining two neutral scalar particles to be massless, $M_H=M_A=0$, which become the corresponding Goldstone bosons that can be eaten if the symmetry is gauged. Choosing the vacuum energy to vanish fixes $V_0=\mu^4/(4\lambda_1)=M_h^2\vsm^2/8$.

\subsection{Bilinears and the monopole winding}

It is useful to introduce the bilinears
\begin{equation}\label{eq:bilinears}
 R^\mu=\Phi^\dagger(\sigma^\mu\otimes\Id)\Phi,\qquad
 n^a=-\Phi^\dagger(\Id\otimes\sigma^a)\Phi\,,
\end{equation}
where $\sigma^\mu=(\Id,\sigma^a)$ and $a=1,2,3$. The potential can be written in the standard bilinear form~\cite{bilinearfieldformalism,bilinearfieldformalism2,Maniatis2006},
\begin{equation}\label{eq:bilinear-potential}
 V=-\frac12 M_\mu R^\mu+\frac14 L_{\mu\nu}R^\mu R^\nu+V_0\,,
\end{equation}
with
\begin{equation}
 \begin{split}
 M_\mu&=(2\mu^2,0,0,0)\,,\\
 L_{\mu\nu}&=\operatorname{diag}
 (4\lambda_1-\lambda_4,\lambda_4,\lambda_4,\lambda_4)\,.
 \end{split}
\end{equation}
The vector $R^a$ is invariant under weak and hypercharge transformations, while $n^a$ is invariant under Higgs family and hypercharge transformations. The neutral vacuum has $R^\mu R_\mu=0$, but $R^\mu R_\mu>0$ can still occur in isolated regions, measuring a departure from the neutrality condition and giving rise to a locally non-zero effective photon mass~\cite{globalmonopoles}.

The neutral vacuum has, by definition, an unbroken symmetry corresponding to the usual electromagnetic symmetry, but it also has an additional unbroken $U(1)$. This is realised in the scalar fields by an HF rotation accompanied by a compensating electroweak transformation, which correspond to rotations about the direction of the respective bilinears. The vacuum manifold is $S^3 \times S^2$, with $\pi_2(S^3\times S^2)=\mathbb Z$, hence supporting monopole winding \cite{battye2011vacuum}.

\subsection{Isolated monopole solutions}

A unit-winding monopole can be written as
\begin{equation}\label{eq:monopole-scalar}
 \Phi_M=\frac{\vsm}{\sqrt2}(U_M\otimes U_M) \begin{pmatrix}0\\ k(r)\\ k_+(r)\\0\end{pmatrix}\,,
\end{equation}
where
\begin{equation}\label{eq:monopole-matrix}
 U_M(\theta,\varphi)=
 \begin{pmatrix}
 \cos\frac\theta2&-\sin\frac\theta2 e^{-\ii\varphi}\\
 \sin\frac\theta2 e^{\ii\varphi}&\cos\frac\theta2
 \end{pmatrix}\,.
\end{equation}
The two bilinear vectors are given by
\begin{equation}\label{eq:monopole-bilinears}
 R^a=n^a=\frac{\vsm^2}{2}(k^2-k_+^2)\widehat r^a\,,
\end{equation}
and hence both have a hedgehog structure. The gauge potentials take the form
\begin{equation}\label{eq:monopole-gauge}
 W_i^a=-\frac{h(r)}{gr}\epsilon^{aij}\widehat r^j\,,
 \qquad
 V_i^a=-\frac{H(r)}{g''r}\epsilon^{aij}\widehat r^j\,,
\end{equation}
with $Y_i=0$~\cite{hopffibration}.

The radial profiles follow by minimising the following static energy, with primes denoting radial derivatives,
\begin{equation}\label{eq:radial-energy}
 \begin{split}
 E_M=4\pi\int_0^\infty\dd r\,\bigg\{& \frac{\vsm^2r^2}{2}(k'^2+k_+'^2)+\frac{\vsm^2}{8}\mathcal A\\
 &+\mathcal B_g[h]+\mathcal B_{g''}[H] +r^2V_M\bigg\}\,,
 \end{split}
\end{equation}
where
\begin{align}
 \mathcal A={}&(k+k_+)^2(h+H-2)^2\nonumber\\
              &+(k-k_+)^2(h-H)^2\,,\label{eq:angular-energy}\\
 \mathcal B_g[h]={}&\frac{1}{g^2}
 \left[h'^2+\frac{h^2(2-h)^2}{2r^2}\right]\,,\\
 V_M={}&\frac{M_h^2\vsm^2}{8}(k^2+k_+^2-1)^2
       +\frac{M_{H^\pm}^2\vsm^2}{2}k^2k_+^2\,.
\end{align}
If a sector remains ungauged, its $\mathcal B$ term is absent and its profile is set to zero in $\mathcal A$.

Regularity of the isolated scalar configuration requires
\begin{equation}\label{eq:monopole-boundary-core}
 k(0)=-k_+(0),\qquad
 \left.\frac{\dd}{\dd r}(k-k_+)\right|_{r=0}=0\,,
\end{equation}
while the vacuum conditions are $k(\infty)=1$ and $k_+(\infty)=0$. Each active gauge profile vanishes at the origin and tends to unity at infinity. At the origin the scalar field is proportional to $(0,1,-1,0)^T$, which is invariant under simultaneous Higgs-family and weak rotations $U\otimes U$, for any $U\in\mathrm{SU}(2)$. The scalar amplitude therefore need not vanish at the core even though both $R^a$ and $n^a$ vanish there. A non-zero $R^\mu R_\mu$ in this region describes the charged core of the monopole.

\begin{figure}
 \centering
 \includegraphics[width=\linewidth]{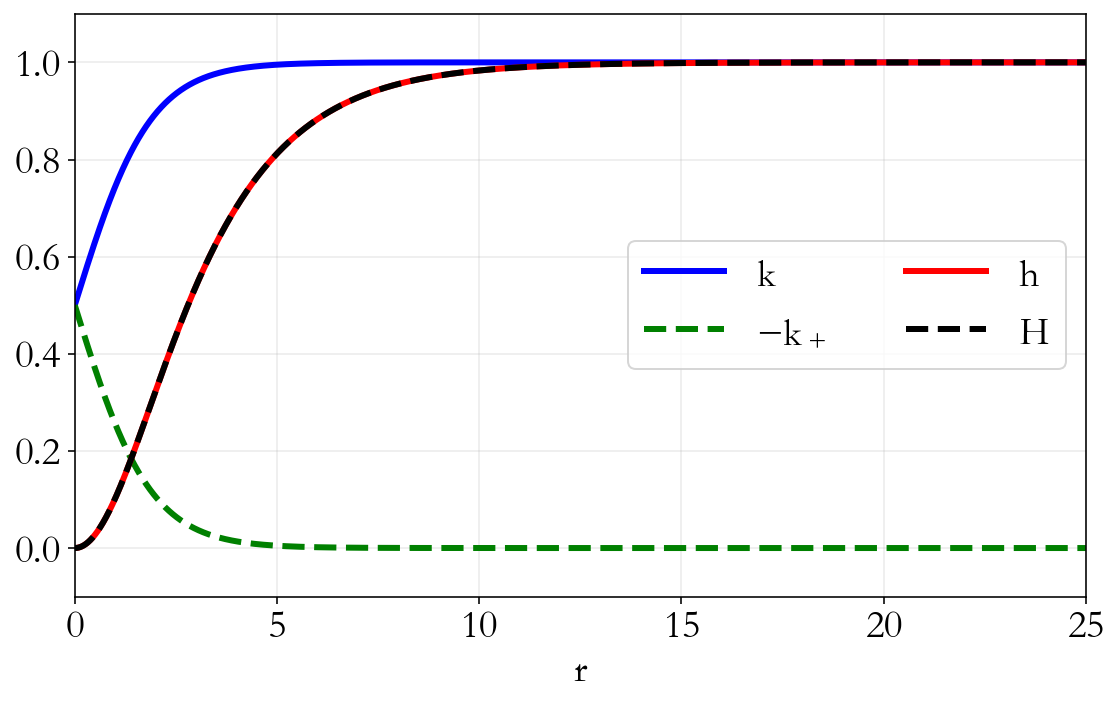}
 \caption{Radial profiles of an isolated monopole used in the dumbbell construction. The neutral and charged scalar profiles $k$ and $k_+$ enter Eq.~\eqref{eq:monopole-scalar}, while $h$ and $H$ are the weak and Higgs-family gauge profiles of Eq.~\eqref{eq:monopole-gauge}. The signed charged profile satisfies $k(0)=-k_+(0)$. The coincident gauge profiles correspond to equal couplings, $g=g''$.}
 \label{fig:monopole-profiles}
\end{figure}

\begin{figure*}
 \centering
 \includegraphics[width=\linewidth]{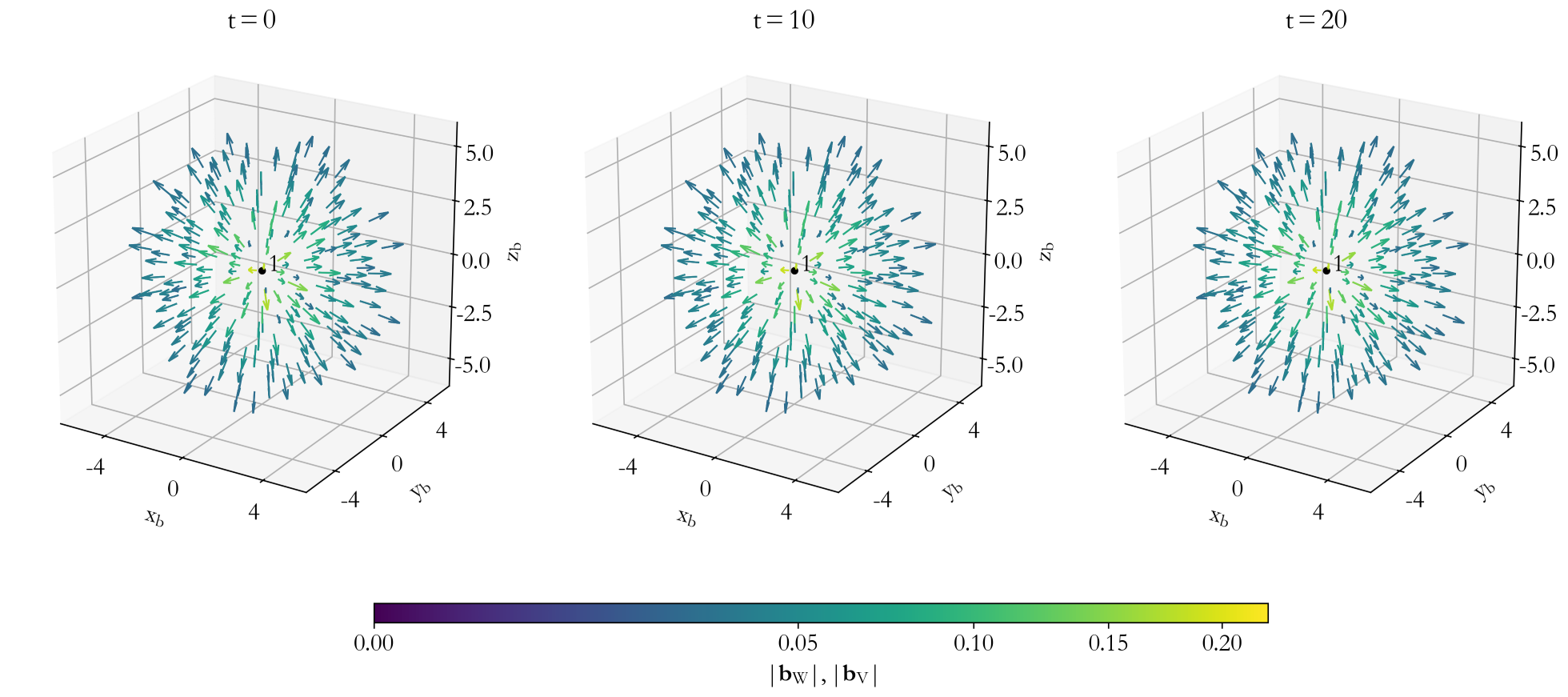}
 \caption{Evolution of the gauge-invariant Higgs-projected magnetic fields $\bm b_W$ and $\bm b_V$ of an isolated monopole, defined by Eq.~\eqref{eq:appendix-projected-magnetic} in Appendix~\ref{sec:numerical-dumbbells}. For $g=g''=1$, the weak and family fields are indistinguishable. Unit-length arrows indicate field direction, while colour shows magnitude. The black marker locates the monopole core. The radial magnetic structure remains unchanged during the evolution, demonstrating persistence over the simulated interval.}
 \label{fig:monopole-frames}
\end{figure*}

When both sectors are gauged, $h,H\to1$ removes the asymptotic angular gradient term in Eq.~\eqref{eq:angular-energy}. The remaining magnetic tail has an integrable energy density. In the global theory, or when a winding sector remains ungauged, a long-range scalar gradient contribution remains and the isolated-monopole energy grows with the infrared cutoff. The radial solutions provide the profiles used in the dumbbell construction, which we determine separately for each choice of gauge couplings and charged scalar mass. Example radial profiles are shown in Fig.~\ref{fig:monopole-profiles}, with Fig.~\ref{fig:monopole-frames} demonstrating that the isolated, finite-energy, monopole solutions persist when dynamically evolved, an assumption that had not been demonstrated prior to this work. Since the hypercharge gauge field is zero everywhere, the Higgs projected magnetic field, $\mathbf{b}_W$ (see Appendix~\ref{sec:numerical-dumbbells}), is proportional to the electromagnetic equivalent, so this also serves as a visual demonstration of the EM magnetic flux.

\subsection{Units and theory choices}

In our numerical calculations we use $M_h=125\,\mathrm{GeV}$ and $\vsm=246\,\mathrm{GeV}$ as measured reference scales~\cite{10.1093/ptep/ptac097}, and introduce
\begin{equation}\label{eq:units}
 \begin{gathered}
 \widetilde x^\mu=M_h x^\mu\,,\qquad
 \widetilde\Phi=\Phi/\vsm\,,\qquad
 \widetilde W_\mu=W_\mu/\vsm\,,\\
 \widetilde V_\mu=V_\mu/\vsm\,,\qquad
 \widetilde Y_\mu=Y_\mu/\vsm\,,\qquad
 \widetilde E=\frac{M_h}{\vsm^2}E\,.
 \end{gathered}
\end{equation}
The dimensionless gauge couplings are $\tilde g = g \vsm / M_h$, and similarly for $\tilde g'$ and $\tilde g''$.

We drop the tildes from this point onwards, with all subsequent distances, times, energies, fields and couplings given in these units.

We refer to the theory with both non-Abelian gauge sectors active as \textit{fully gauged}. The \textit{electroweak-only} theory has $g''=0$, and the \textit{global} theory has all gauge couplings set to zero. The numerical comparisons use the parameter sets in Table~\ref{tab:theories}. In the gauged sets $g'/g=0.547$, which is the coupling of the rescaled standard model; $g=1$ is the chosen numerical normalisation. We define the charged-scalar mass ratio by $\epsilon=M_{H^\pm}/M_h$.

\begin{table}
 \centering
 \setlength{\tabcolsep}{5pt}
 \begin{tabular}{lcccc}
 \toprule
 Theory & $g$ & $g'$ & $g''$ & $\epsilon$\\
 \midrule
 Global & 0 & 0 & 0 & 1\\
 Electroweak-only & 1 & 0.547 & 0 & 1\\
 Fully gauged & 1 & 0.547 & 0.5 & 1\\
 Fully gauged & 1 & 0.547 & 1 & 1\\
 Fully gauged & 1 & 0.547 & 2 & 1\\
 Fully gauged & 1 & 0.547 & 1 & 2\\
 \bottomrule
 \end{tabular}
 \caption{Parameter sets used in the numerical comparisons, in the dimensionless convention of Eq.~\eqref{eq:units}. Each set uses its own isolated monopole profiles.}
 \label{tab:theories}
\end{table}

The individual monopole solutions are found to generally have $Y_i=0$. We construct our dumbbells under this assumption, and simulate the configurations subject to a non-zero $g'$ coupling, allowing the hypercharge field to evolve freely. Setting $g'=0$ gives indistinguishable evolution within our measured precision.

\section{Dumbbell ansatz}\label{sec:ansatz}

\subsection{Separation and relative twists}

We place a monopole at $\bm x_1=(0,0,-d/2)$ and an antimonopole at $\bm x_2=(0,0,+d/2)$, such that $d$ is their separation. Let $(r_i,\theta_i,\varphi)$ denote spherical coordinates centred on core $i$, with a common azimuthal angle because both cores lie on the $z$ axis. We use $U_{M1}=U_M(\theta_1,\varphi)$ and $U_{A2}=U_M(\theta_2+\pi,\varphi)$ for the monopole and antimonopole winding matrices, respectively.

Relative twists have been used to parametrise monopole--antimonopole configurations in the adjoint Higgs model~\cite{Saurabh_2017}. In the present model, independent twists in the family and weak sectors are introduced by
\begin{equation}\label{eq:twist-matrix}
 T_\gamma=\begin{pmatrix}
 e^{+\ii\gamma/2}&0\\0&e^{-\ii\gamma/2}
 \end{pmatrix}\,,
\end{equation}
giving
\begin{equation}\label{eq:dumbbell-rotations}
 U_H=U_{M1}T_{\gamma_H}U_{A2}\,,\qquad
 U_W=U_{M1}T_{\gamma_W}U_{A2}\,.
\end{equation}
Here $U_W$ represents the weak $\mathrm{SU}(2)_L$ transformation. We also use the alternative twist basis
\begin{equation}\label{eq:pm-angles}
 \gamma_+=\frac{\gamma_H+\gamma_W}{2}\,,\qquad
 \gamma_-=\frac{\gamma_H-\gamma_W}{2}\,,
\end{equation}
with inverse relations $\gamma_H=\gamma_++\gamma_-$ and $\gamma_W=\gamma_+-\gamma_-$. 

Simultaneously reversing the twists, $(\gamma_H,\gamma_W)\mapsto(-\gamma_H,-\gamma_W)$, gives a symmetry-related configuration with the same energy. In the alternative coordinates this corresponds to $(\gamma_+,\gamma_-)\mapsto(-\gamma_+,-\gamma_-)$. Therefore, we may  represent the angular space using the
half-domain $\gamma_-\geq0$.

\subsection{Scalar field construction}

Let $k_i=k(r_i)$ and $k_{+i}=k_+(r_i)$ be the isolated profiles for the theory under consideration. We define
\begin{equation}\label{eq:pair-profiles}
 \begin{split}
 F_1&=k_1k_2+\widehat k_{+1}k_{+2}\,,\\
 F_+&=k_1k_{+2}+\widehat k_{+1}k_2\,,
 \end{split}
\end{equation}
and write the scalar ansatz as
\begin{equation}\label{eq:dumbbell-scalar}
 \Phi_{\mathrm{DB}}=\frac{1}{\sqrt2}(U_H\otimes U_W)
             \begin{pmatrix}0\\F_1\\F_+\\0\end{pmatrix}\,.
\end{equation}
When the cores are well separated, the profiles of the distant core approach their vacuum values and the construction reduces locally to an oriented isolated monopole or antimonopole. At finite separation, overlap of the isolated profiles gives corrections to this isolated limit. The ansatz therefore defines a family of interacting trial configurations.

For unequal twists we \textit{re-phase} the charged profile associated with the monopole according to
\begin{equation}\label{eq:core-phase}
 \widehat k_{+1}=e^{\ii\Delta\gamma}k_{+1}\,,\qquad
 \Delta\gamma=\gamma_H-\gamma_W=2\gamma_-\,.
\end{equation}
This re-phasing is required to recover a regular monopole core in the well-separated limit. 

The isolated profiles satisfy $k_1(0)=-k_{+1}(0)$, giving core fields proportional to $(0,1,-1,0)^T$ and is invariant under $U\otimes U$ for any $U\in\mathrm{SU}(2)$. The common angular rotation $U_{M1}\otimes U_{M1}$ therefore introduces no angular dependence at the core. For these interacting configurations, regularity requires the scalar field to approach a finite value independent of the direction of approach to the core. For the ordering in Eq.~\eqref{eq:dumbbell-rotations}, $U_{A2} \to -\mathbb {I}_2$ as $r_1 \to 0$, and the twist matrices multiply the two non-zero components by $e^{\ii\Delta\gamma/2}$ and $e^{-\ii\Delta\gamma/2}$, respectively. These components must remain equal and opposite to produce the invariant singlet, requiring $(F_+ + e^{i\Delta\gamma}F_1) |_{r_1=0}=0$. Without rephasing, unequal twists generally violate this condition even when the distant cores take their vacuum values. The factor $e^{\ii\Delta\gamma}$ compensates this relative phase and restores the regular isolated-core limit.

At finite separation however, the residual in the core regularity condition is $\left. (F_+ + e^{i\Delta\gamma}F_1)\right |_{r_1=0} = k(0)k_+(d) (1 - e^{2i\Delta\gamma})$. For the fully gauged profiles, $|k_+(5)| < 1\times10^{-2}$ at the closest separation considered, decreasing to less than $1\times10^{-4}$ and $1\times10^{-7}$ at $d=10$ and $d=20$, respectively. For the global profiles, the corresponding values are $|k_+(d)|< 5\times10^{-2}$, $1\times10^{-2}$ and $5\times10^{-3}$
at $d=5$, $10$ and $20$, respectively, and for the electroweak-only profiles they are found to be less than $1.5\times10^{-2}$, $5\times10^{-4}$ and $1\times10^{-6}$. The finite separation residual is therefore largest in the global theory. For $\Delta\gamma\in \pi \mathbb{Z}$ the residual vanishes, while for generic unequal twists the finite-separation construction is approximately regular, with a residual controlled by the distant charged profile as described.

Of interest is also the angular structure of the bilinears $\widehat{\bm R}$ and $\widehat{\bm n}$. In the vacuum, the monopole profiles contribute a common magnitude, while the orientations are determined separately by $U_H$ and $U_W$, respectively. In the far field, $\theta_1,\theta_2\to\theta$, which gives
\begin{equation}\label{eq:dumbbell-bilinear-limits}
 \begin{aligned}
 \widehat{\bm R}\ \longrightarrow{}& -\cos\theta\,\widehat{\bm r}-\sin\theta\left(\cos\gamma_H\,\widehat{\bm\theta}
-\sin\gamma_H\,\widehat{\bm\varphi}\right),\\
 \widehat{\bm n}\ \longrightarrow{}& -\cos\theta\,\widehat{\bm r}-\sin\theta\left(\cos\gamma_W\,\widehat{\bm\theta}
 -\sin\gamma_W\,\widehat{\bm\varphi}\right).
 \end{aligned}
\end{equation}
We would like to highlight the connection of the bilinear structure to that of the electroweak sphaleron ~\cite{battye2026hopffibrationmonopolesstandard},
\begin{equation}\label{eq:sphaleron-projection}
 \widehat{\bm n}_{\mathrm{sph}} =\cos\theta\,\widehat{\bm r} +\sin\theta\,\widehat{\bm\theta}
 =\begin{pmatrix}
   \sin2\theta\cos\varphi\\
   \sin2\theta\sin\varphi\\
   \cos2\theta
  \end{pmatrix}.
\end{equation}
Thus with our winding conventions, the interesting far-field limits are
\begin{equation}
 \begin{aligned}
 \widehat{\bm R}&\longrightarrow
 \begin{cases}
  -\widehat{\bm n}_{\mathrm{sph}},&\gamma_H=0,\\
  -\widehat{\bm z},&\gamma_H=\pi,
 \end{cases}\\
 \widehat{\bm n}&\longrightarrow
 \begin{cases}
  -\widehat{\bm n}_{\mathrm{sph}},&\gamma_W=0,\\
  -\widehat{\bm z},&\gamma_W=\pi.
 \end{cases}
 \end{aligned}
\end{equation}
These limits identify the asymptotic bilinear geometry; we shall consider their role in the observed dynamics in Sec.~\ref{sec:dynamics} \footnote{Our choice of $T_\gamma=\exp(+\ii\gamma\sigma^3/2)$ uses the opposite twist sign to ref.~\cite{battye2026hopffibrationmonopolesstandard}. With the product ansatz used here, the far-field bilinears are the negatives of those discussed in that work, although the sphaleron connection remains.}.

\subsection{Gauge fields}
We choose the gauge potentials to compensate the leading scalar gradients away from the cores. We first construct the potentials $\widetilde W_i^a$ and $\widetilde V_i^a$ at their vacuum values, $F_1=1$ and $F_+=0$ and $h=H=1$, while retaining the two-centre angular winding given by $U_H\otimes U_W$. The isolated monopole gauge profiles are restored at the end of the construction. The same winding matrices determine the scalar and gauge fields, so changing either twist changes both parts of the ansatz.

To make the cancellation explicit, we work locally in unitary gauge, applying $U_H^\dagger\otimes U_W^\dagger$ to remove the explicit scalar winding matrices. The scalar fields then take the form $(0,F_1,F_+,0)^T/\sqrt2$. For $X=H,W$, the corresponding adjoint rotations are defined using the convention of ref.~\cite{hopffibration},
\begin{equation}\label{eq:adjoint-rotation}
 \begin{aligned}
 U_X^\dagger\sigma^a U_X&=\mathcal R_X^{ab}\sigma^b\,,\\
 \mathcal R_X^{ab}&=\frac12\operatorname{Tr}
       (\sigma^aU_X\sigma^bU_X^\dagger)\,.
 \end{aligned}
\end{equation}
The gauge transformation rotates the original potentials by $\mathcal R_W^T$ and $\mathcal R_H^T$ and introduces terms from the position dependence of the winding matrices. We write these coupling-independent connections as
\begin{equation}\label{eq:body-connection}
 \begin{aligned}
 \ell_{Hi}^a\sigma^a&=-2\ii U_H^\dagger\partial_iU_H\,,\\
 \ell_{Wi}^a\sigma^a&=-2\ii U_W^\dagger\partial_iU_W\,.
 \end{aligned}
\end{equation}

In the vacuum, the scalar gradient energy density therefore becomes
\begin{equation}\label{eq:vacuum-gradient-assignment}
 \begin{aligned}
 &(D_i\Phi)^\dagger D_i\Phi\ \longrightarrow\\
&\frac18\Bigg\{
   \sum_{a=1}^2
   \left(\ell_{Hi}^a+g''\mathcal R_H^{ba}\widetilde V_i^b\right)^2+\sum_{a=1}^2
   \left(\ell_{Wi}^a+g\mathcal R_W^{ba}\widetilde W_i^b\right)^2\\
 &\qquad+\Big[\ell_{Hi}^3-\ell_{Wi}^3+g'Y_i
   +g''\mathcal R_H^{b3}\widetilde V_i^b
   -g\mathcal R_W^{b3}\widetilde W_i^b\Big]^2
 \Bigg\}\,.
 \end{aligned}
\end{equation}
The first two sums require cancellation of the two gauge components transverse to the third internal direction, $\widehat e_3=(0,0,1)$. The final square constrains the difference between the longitudinal weak and family connections, together with the hypercharge potential. These combinations of $l_{Xi}^a$ and the rotated gauge fields, and are nothing more than the gauge transformation required to enter unitary gauge. In this gauge, only the $z$ directed components can remain non-zero in the vacuum, due to the possibility of cancellation in the final term, which is a consequence of the unbroken symmetry. The simulations are not performed in unitary gauge so we perform the inverse transformation to acquire the initial field configurations, which are set up on the lattice.

For the present ansatz we choose $Y_i=0$, as is general to the individual monopoles, and satisfy this last constraint using the two non-Abelian fields. The required cancellation can then be written as
\begin{equation}\label{eq:vacuum-connection-matching}
 \begin{aligned}
 \ell_{Wi}+g\mathcal R_W^T\widetilde W_i&=c_i\widehat e_3\,,\\
 \ell_{Hi}+g''\mathcal R_H^T\widetilde V_i&=c_i\widehat e_3\,.
 \end{aligned}
\end{equation}
The longitudinal weak and family connections act with opposite signs on the vacuum scalar, and thus their contributions cancel with the use of the same coefficient $c_i$. This cancellation fixes the relative contribution, however the common value of $c_i$ remains undetermined.

We fix this freedom by the symmetric choice,
\begin{equation}\label{eq:longitudinal-choice}
 c_i=\frac12\left(\ell_{Wi}^3+\ell_{Hi}^3\right)\,,
\end{equation}
such that we obtain the asymptotic gauge potentials
\begin{equation}\label{eq:asymptotic-gauge}
 \begin{split}
 \widetilde W_i^a&=\frac{1}{g}\mathcal R_W^{ab}
                  (c_i\widehat e_3^b-\ell_{Wi}^b)\,,\\
 \widetilde V_i^a&=\frac{1}{g''}\mathcal R_H^{ab}
                  (c_i\widehat e_3^b-\ell_{Hi}^b)\,.
 \end{split}
\end{equation}
This assignment cancels the covariant scalar gradient in the vacuum limit. The gauge fields can nevertheless have non-zero curvature and hence magnetic energy, as discussed in Sec.~\ref{sec:energy-analytic}. This is a choice within our ansatz, not a result of minimising the magnetic energy.

Finally, we restore the isolated monopole gauge profiles throughout the box,
\begin{equation}\label{eq:dumbbell-gauge}
 \begin{split}
 W_i^a&=h(r_1)h(r_2)\widetilde W_i^a\,,\\
 V_i^a&=H(r_1)H(r_2)\widetilde V_i^a\,,
 \end{split}
\end{equation}
regularising the gauge potentials near the cores and recovering the vacuum construction away from them.

\subsection{Global and partially gauged restrictions}

The scalar field, core ordering and twist definitions are retained in all considered theories. In the electroweak-only case we omit $V_i^a$ and in the global case all gauge potentials are absent. For an active sector we use the same coupling-independent connections and longitudinal prescription as in Eqs.~\eqref{eq:body-connection}--\eqref{eq:asymptotic-gauge}.

The asymptotic cancellation of both winding sectors applies to the fully gauged case. Removing one sector leaves the scalar gradients which that sector would otherwise cancel. The radial scalar profiles must also be replaced by those appropriate to the restricted theory; simply removing a gauge field while retaining the fully gauged scalar profiles would give a different set of configurations.

The initial scalar time derivatives and electric fields are set to zero. All scalar and active gauge fields depend on $d,\gamma_H,\gamma_W$, or equivalently $d,\gamma_+,\gamma_-$. We next investigate the evolution of these configurations from rest, before examining the energy landscape of the ansatz to interpret the observed behaviour.

\section{Dumbbell dynamics}\label{sec:dynamics}

Having specified the dumbbell configurations, we now consider their evolution from rest. We describe the evolutions using the measured separation and twists $d(t)$, $\gamma_H(t)$ and $\gamma_W(t)$, or equivalently $d(t)$, $\gamma_+(t)$ and $\gamma_-(t)$. We evolve configurations with a wide range of initial separations and twists for each theory in Table~\ref{tab:theories}. The results include attraction, repulsion and persistence at finite separation. We observe qualitatively different behaviour once the symmetries are gauged, which we interpret using the static energy landscapes and analytic estimates for the individual components in Sec.~\ref{sec:energy-landscapes}.

For the numerically minded reader, summaries of the lattice gauge theory formulation and the procedures used for extracting the separation and twists of an evolving state can be found in Appendix~\ref{sec:appendix_numerical}.

\subsection{Separation and twist evolution}
\label{sec:dynamics-trajectories}

\begin{figure*}
 \centering
 \subfloat[Global]{\includegraphics[width=0.46\textwidth]{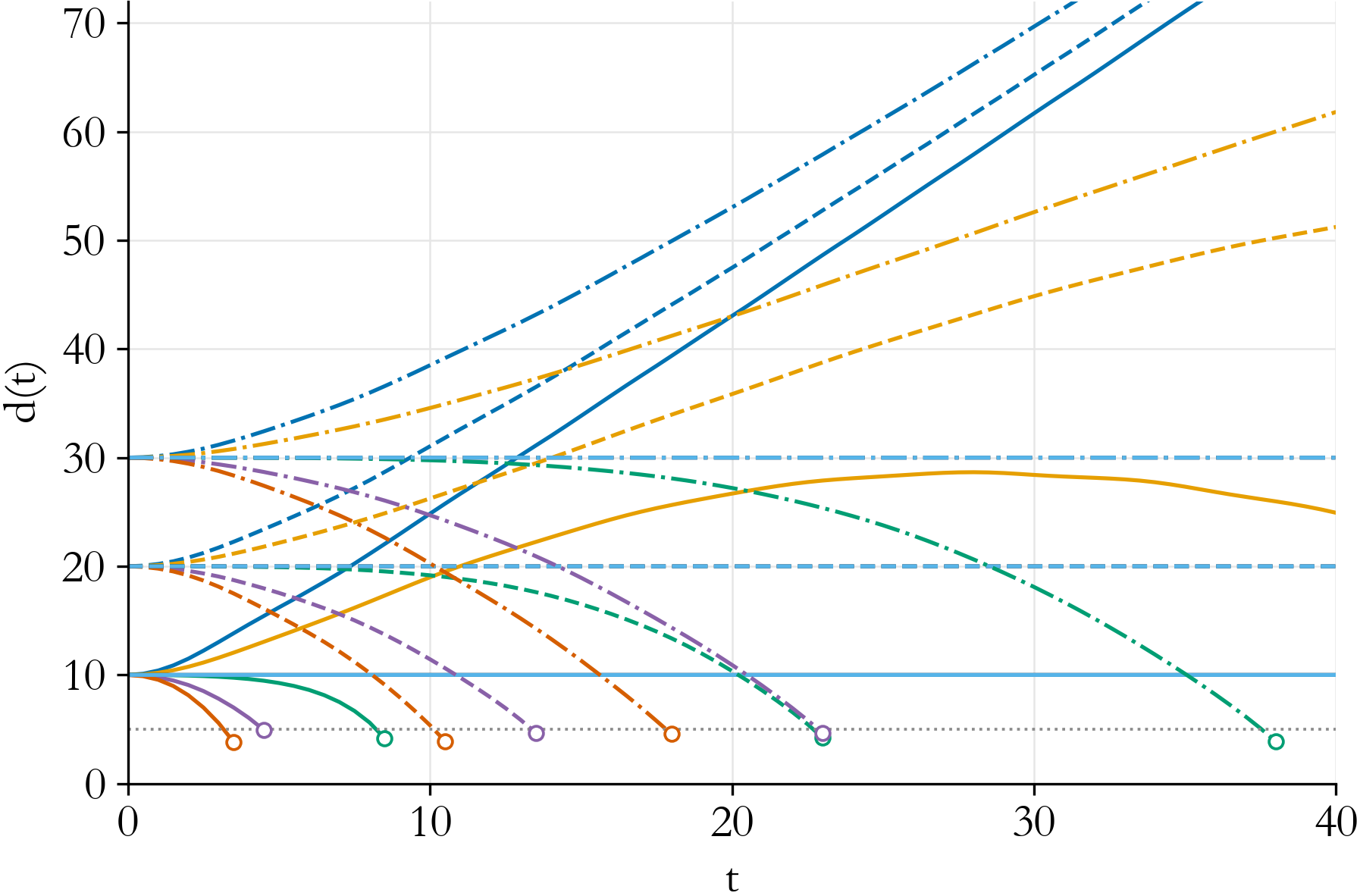}}\hfill
 \subfloat[Electroweak only]{\includegraphics[width=0.46\textwidth]{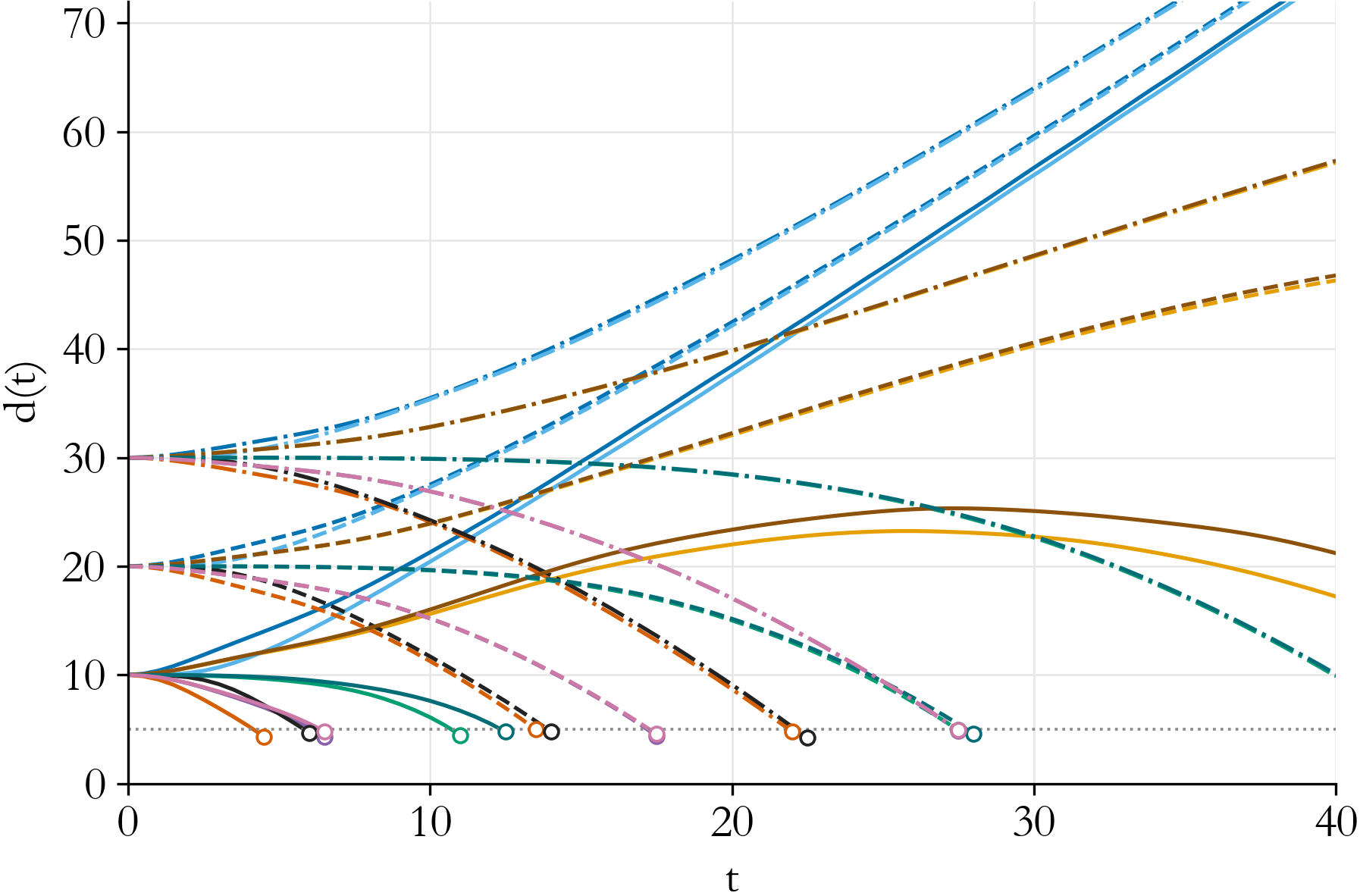}}\\
 \subfloat[Fully gauged: $g''=1,\, \epsilon = 1$]{\includegraphics[width=0.46\textwidth]{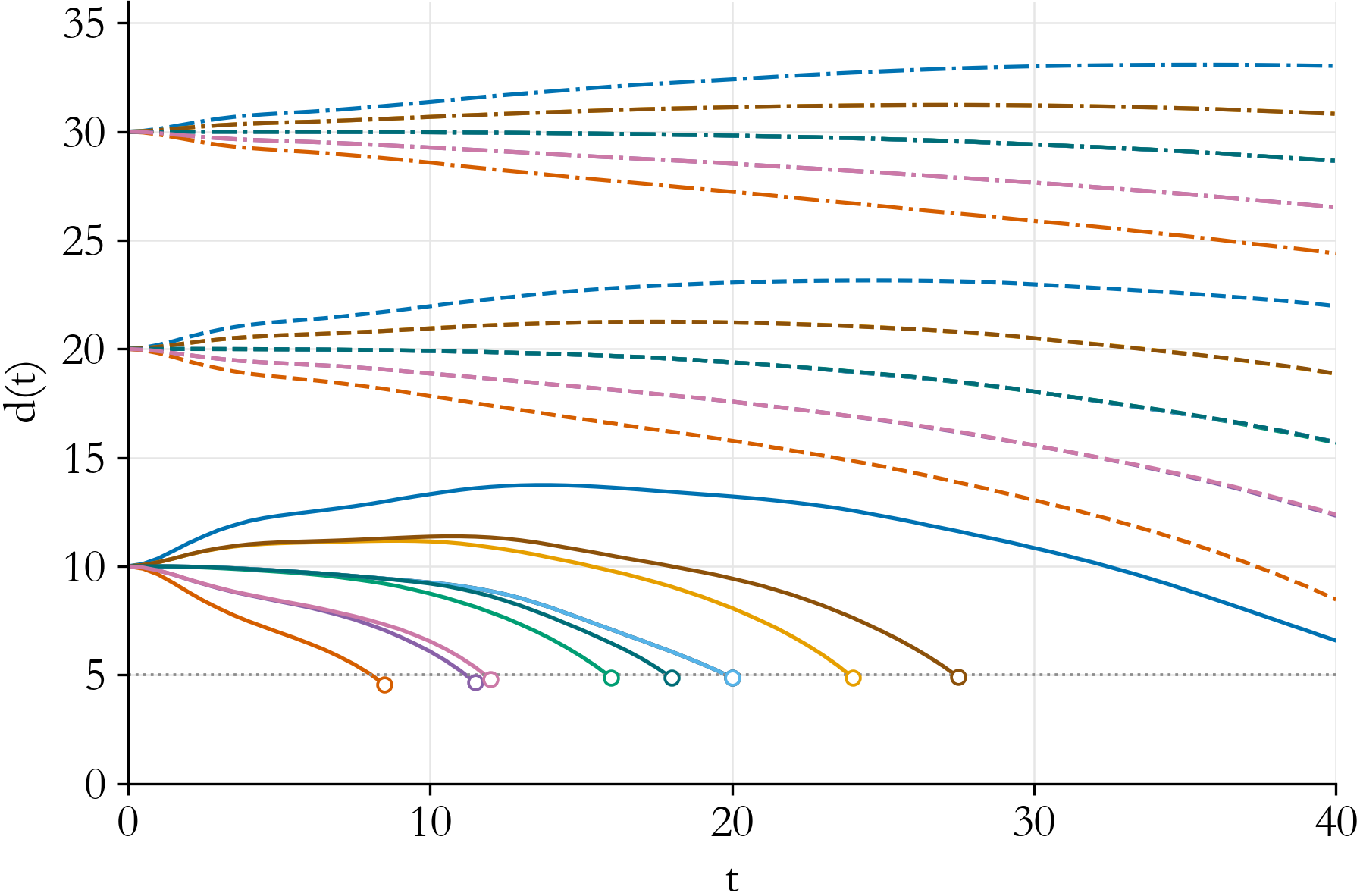}}\hfill
 \subfloat[Fully gauged: $g''=1,\, \epsilon = 2$]{\includegraphics[width=0.46\textwidth]{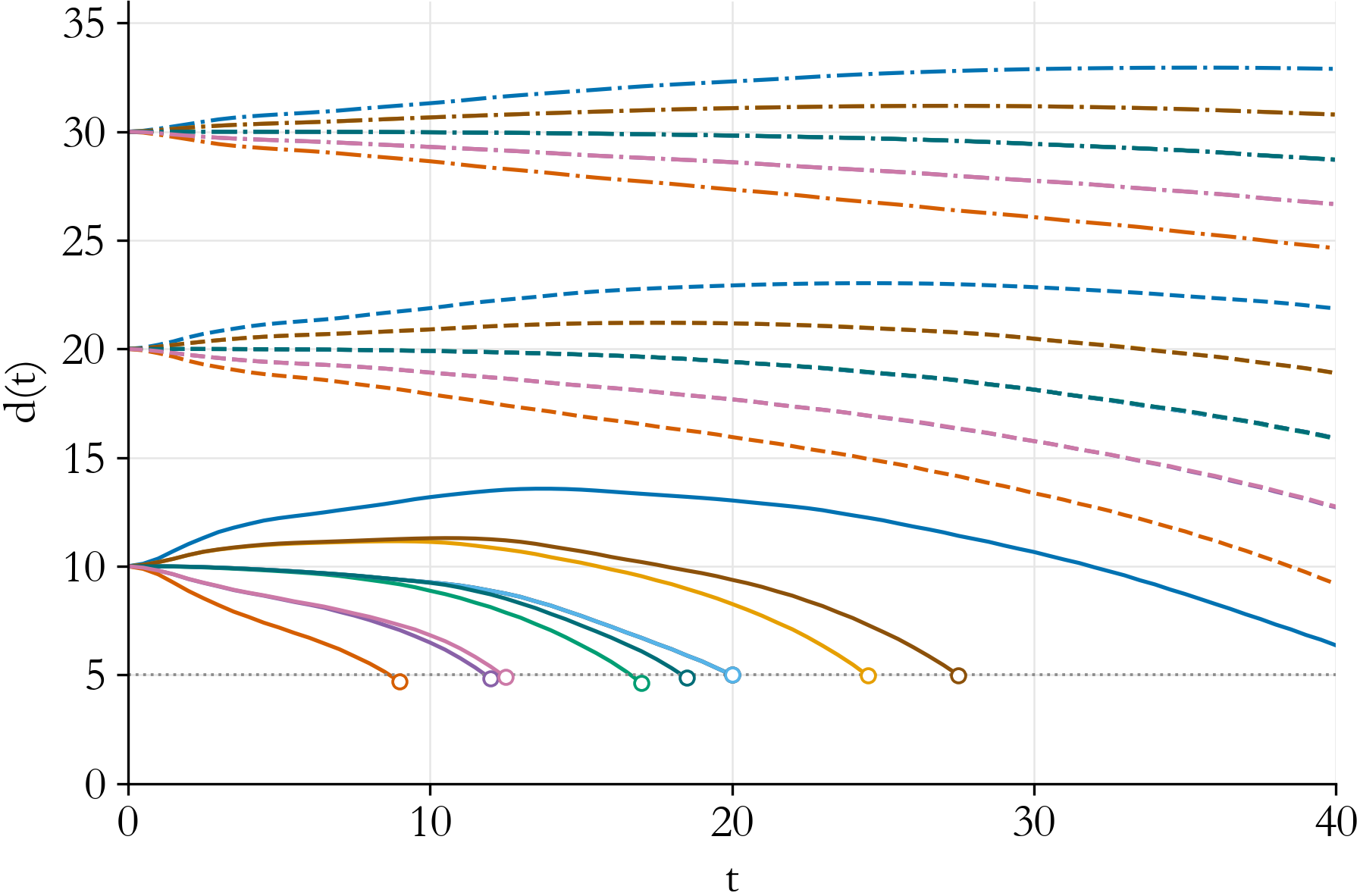}}\\
 \subfloat[Fully gauged: $g''=0.5,\, \epsilon = 1$]{\includegraphics[width=0.46\textwidth]{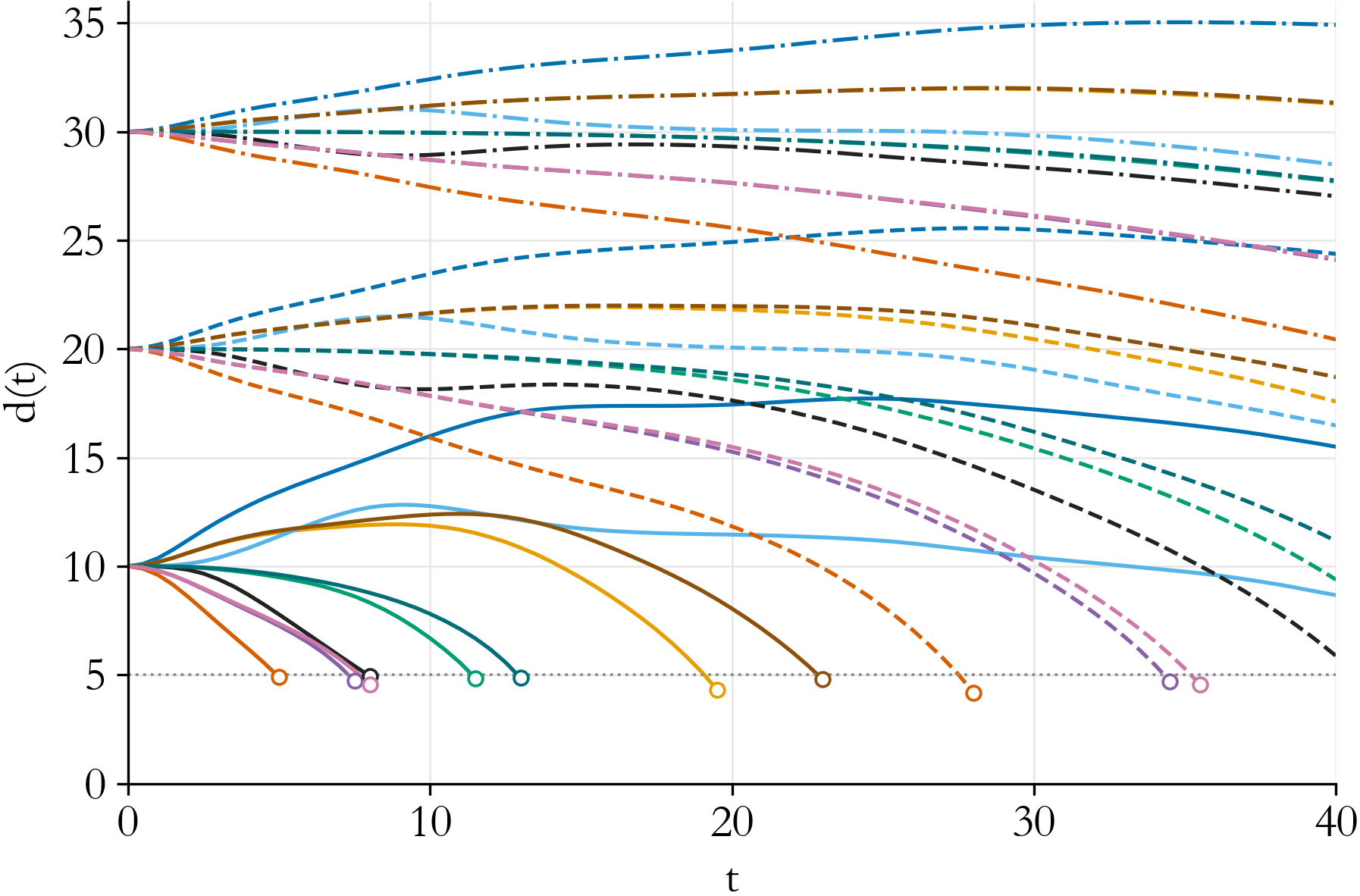}}\hfill
\subfloat[Fully gauged: $g''=2,\, \epsilon = 1$]{\includegraphics[width=0.46\textwidth]{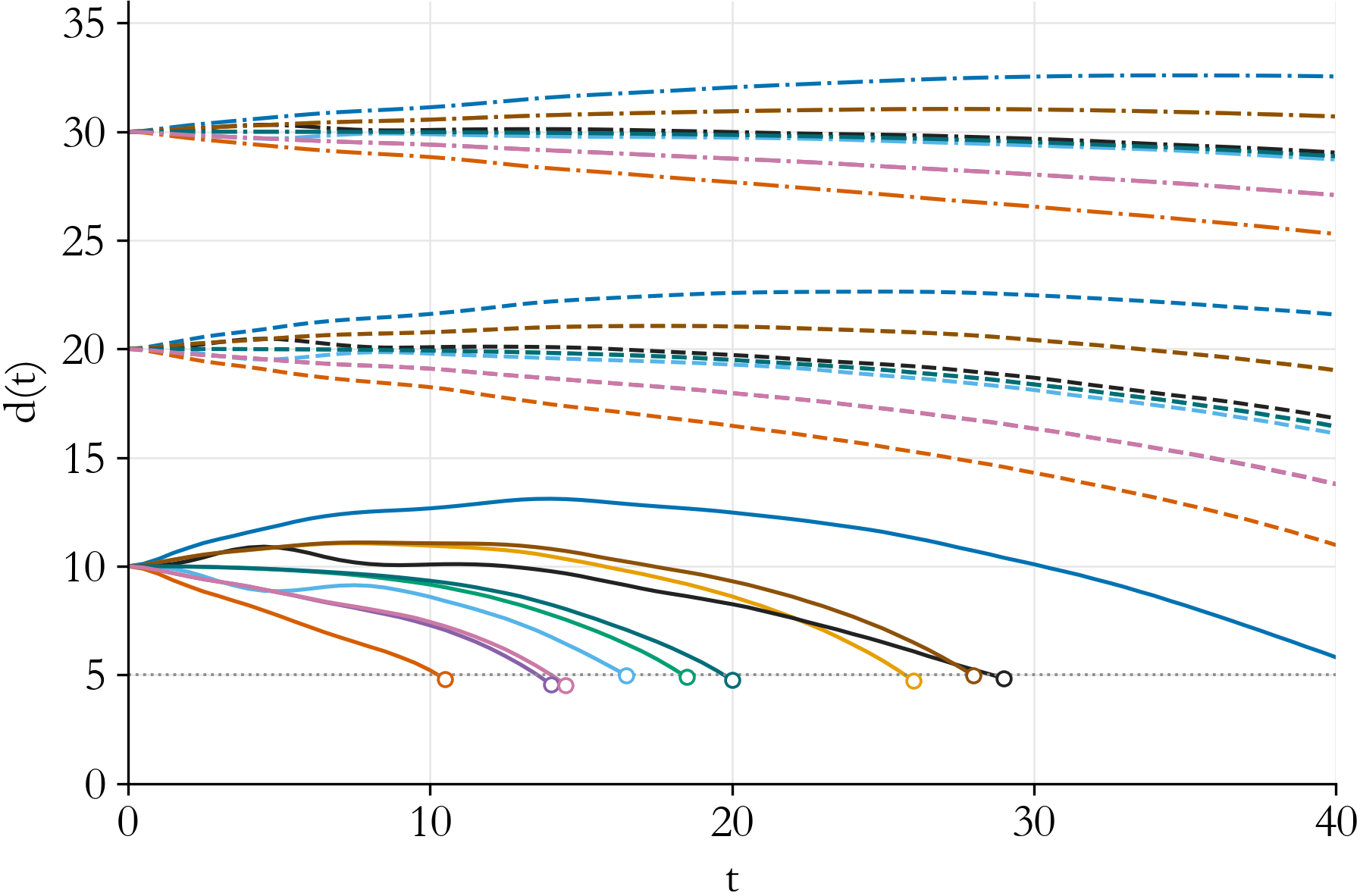}}\\[8pt]
\includegraphics[width=0.75\textwidth]{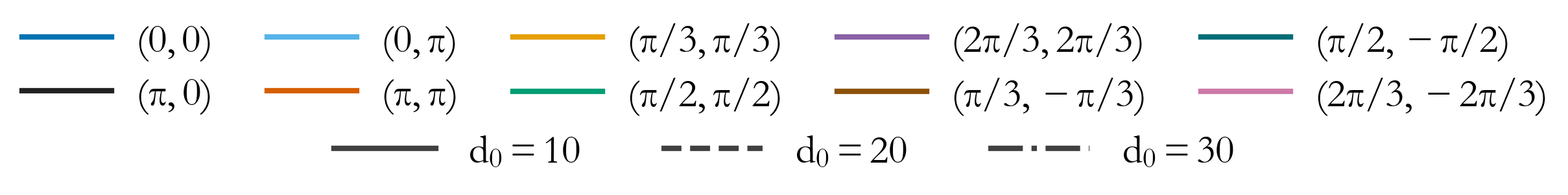}
 \caption{Measured separation $d(t)$ of dumbbells released from rest in the six parameter sets of Table~\ref{tab:theories}, where $\epsilon=M_{H^\pm}/M_h$ is the charged scalar mass ratio. Colours identify the initial twists $(\gamma_H,\gamma_W)$, and solid, dashed and dot-dashed lines denote $d_0=10$, $20$ and $30$, respectively. When initial twists related by simultaneous sign reversal give identical histories, only one representative is shown. The dotted line is the stopping threshold $d=5$; open markers show the last sample of runs terminated after falling below it. Note the different vertical scales in panels (a,b) and (c)--(f); strongly repulsive histories can leave the displayed range. All runs use a $512^3$ lattice with $\Delta x=0.25$, $\Delta t=0.05$ and a maximum time $t=40$, in the units of Sec.~\ref{sec:model}.}
 \label{fig:dyn-separation}
\end{figure*}

In Fig.~\ref{fig:dyn-separation} we present the separation histories for the six parameter sets in Table~\ref{tab:theories}, using initial separations $d_0=10$, $20$ and $30$. We evolve the configurations to $t=40$, using this cutoff to reduce sensitivity to radiation reflected from the boundaries. Evolution was stopped if the measured separation fell below $d=5$ or at the tracking and boundary limits described in Appendix~\ref{sec:numerical-dumbbells}. The annihilation of the monopole--antimonopole pairs was not followed.

\begin{figure*}
 \centering
 \subfloat[Global]{\includegraphics[width=0.48\textwidth]{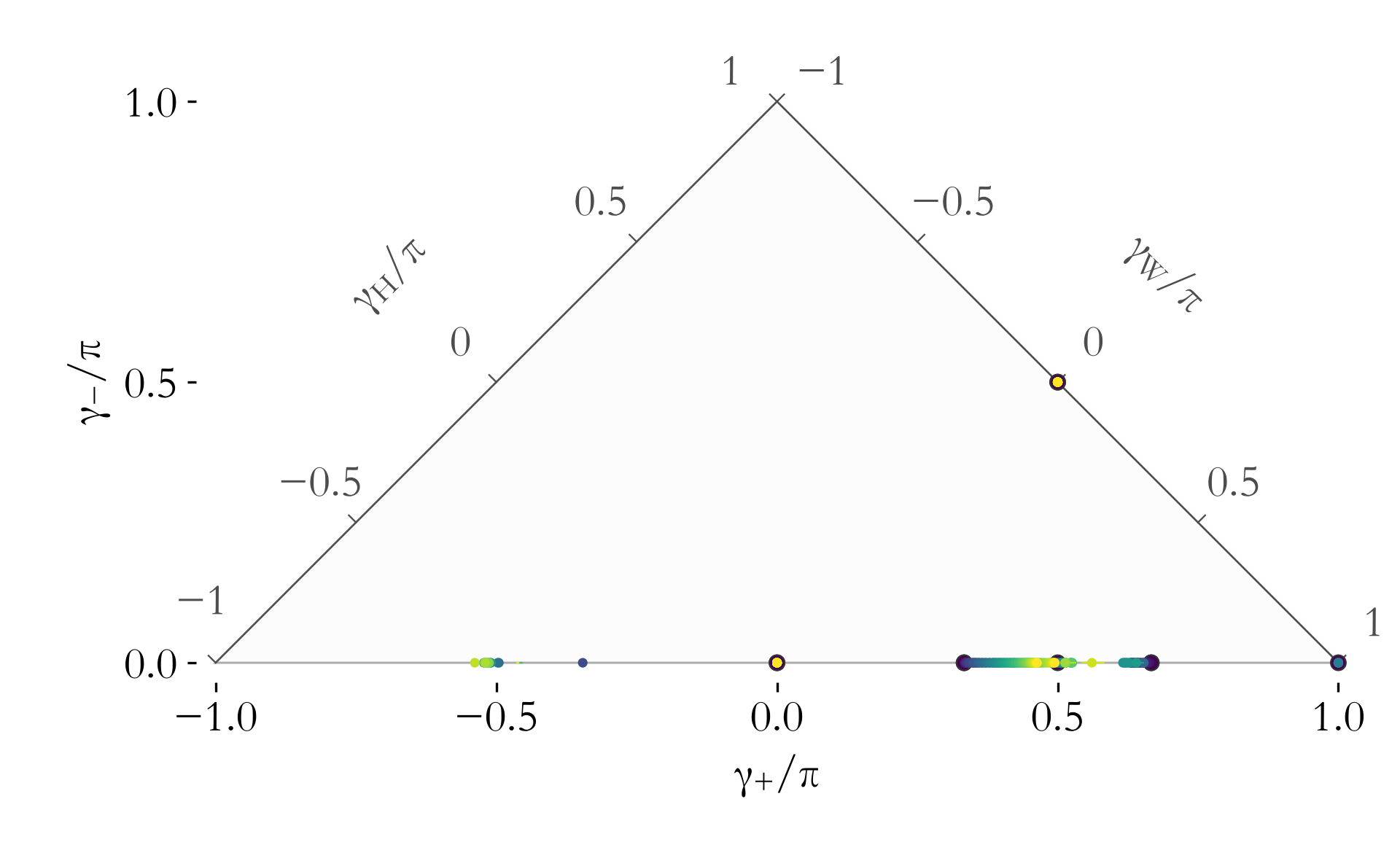}}\hfill
 \subfloat[Electroweak only]{\includegraphics[width=0.48\textwidth]{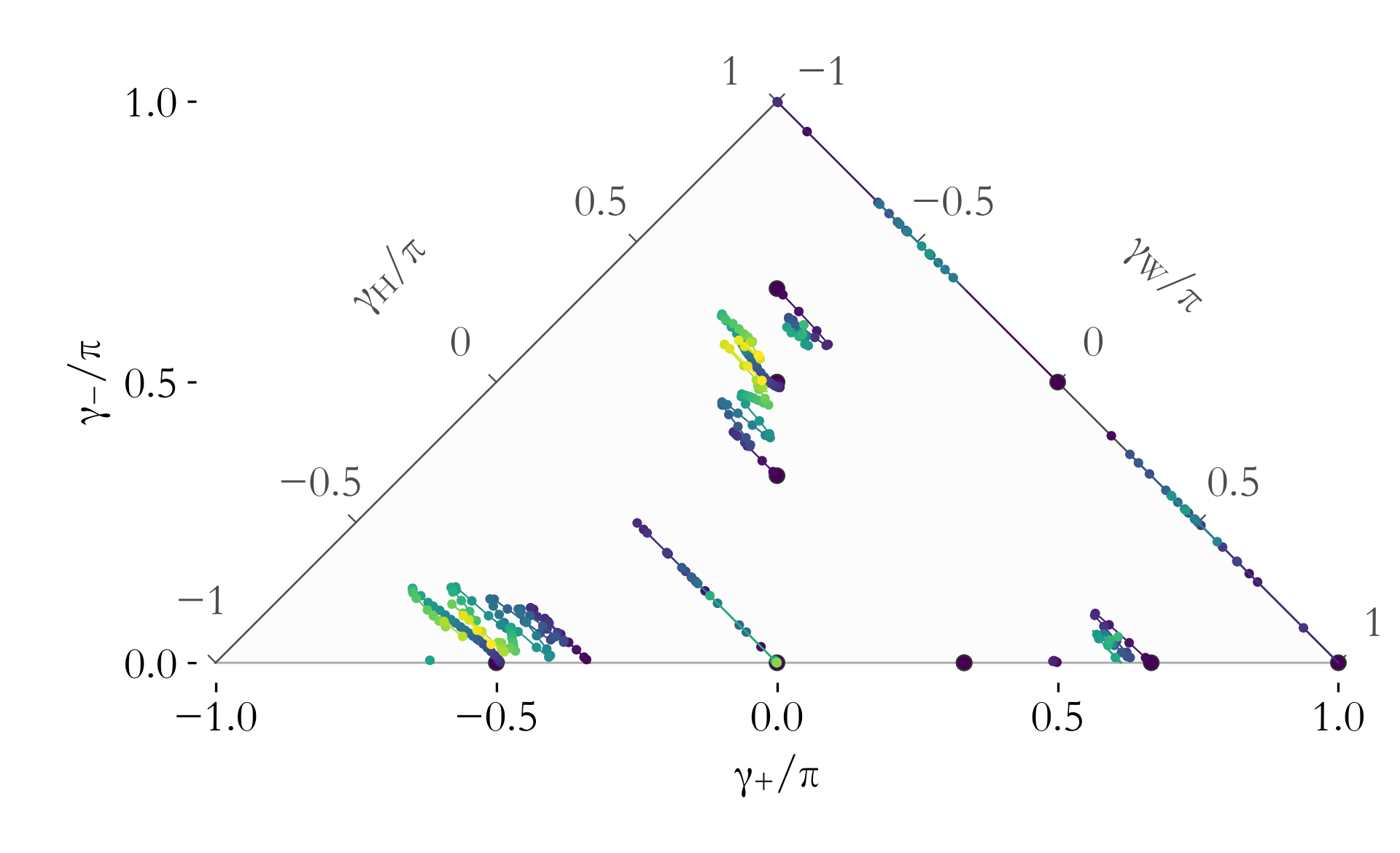}}\\
 \subfloat[Fully gauged: $g''=1,\, \epsilon = 1$]{\includegraphics[width=0.48\textwidth]{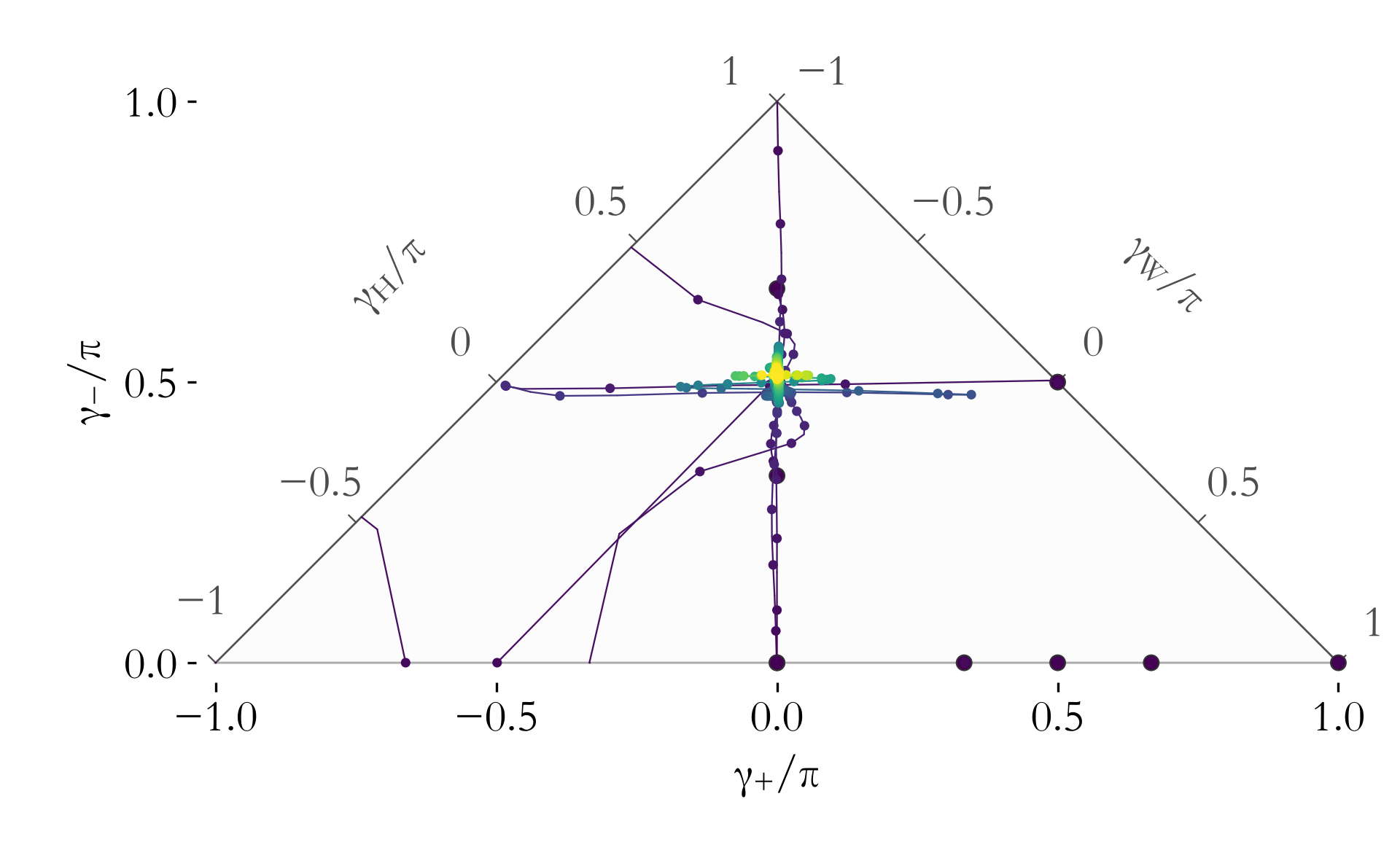}}\hfill
 \subfloat[Fully gauged: $g''=1,\, \epsilon = 2$]{\includegraphics[width=0.48\textwidth]{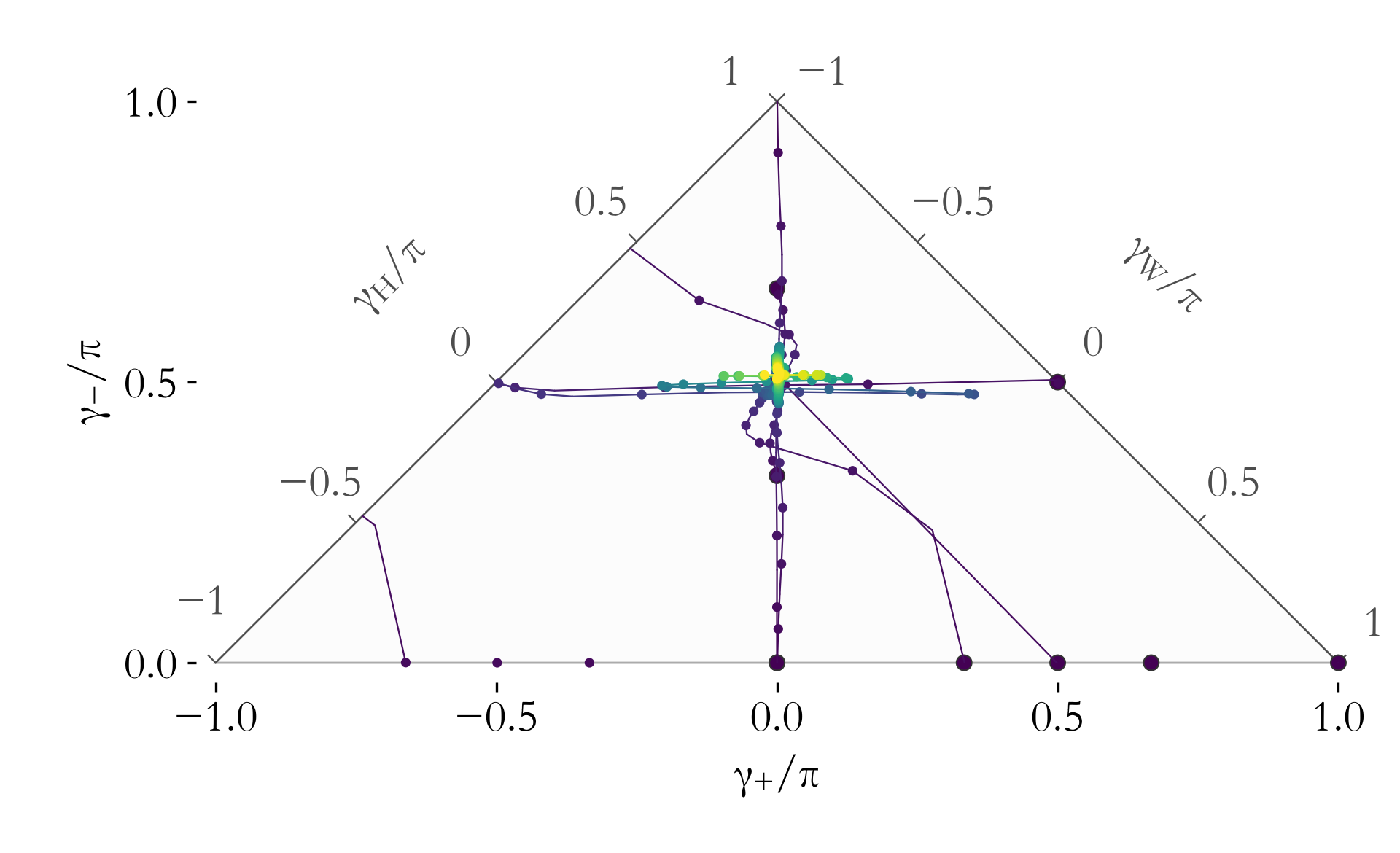}}\\
 \subfloat[Fully gauged: $g''=0.5,\, \epsilon = 1$]{\includegraphics[width=0.48\textwidth]{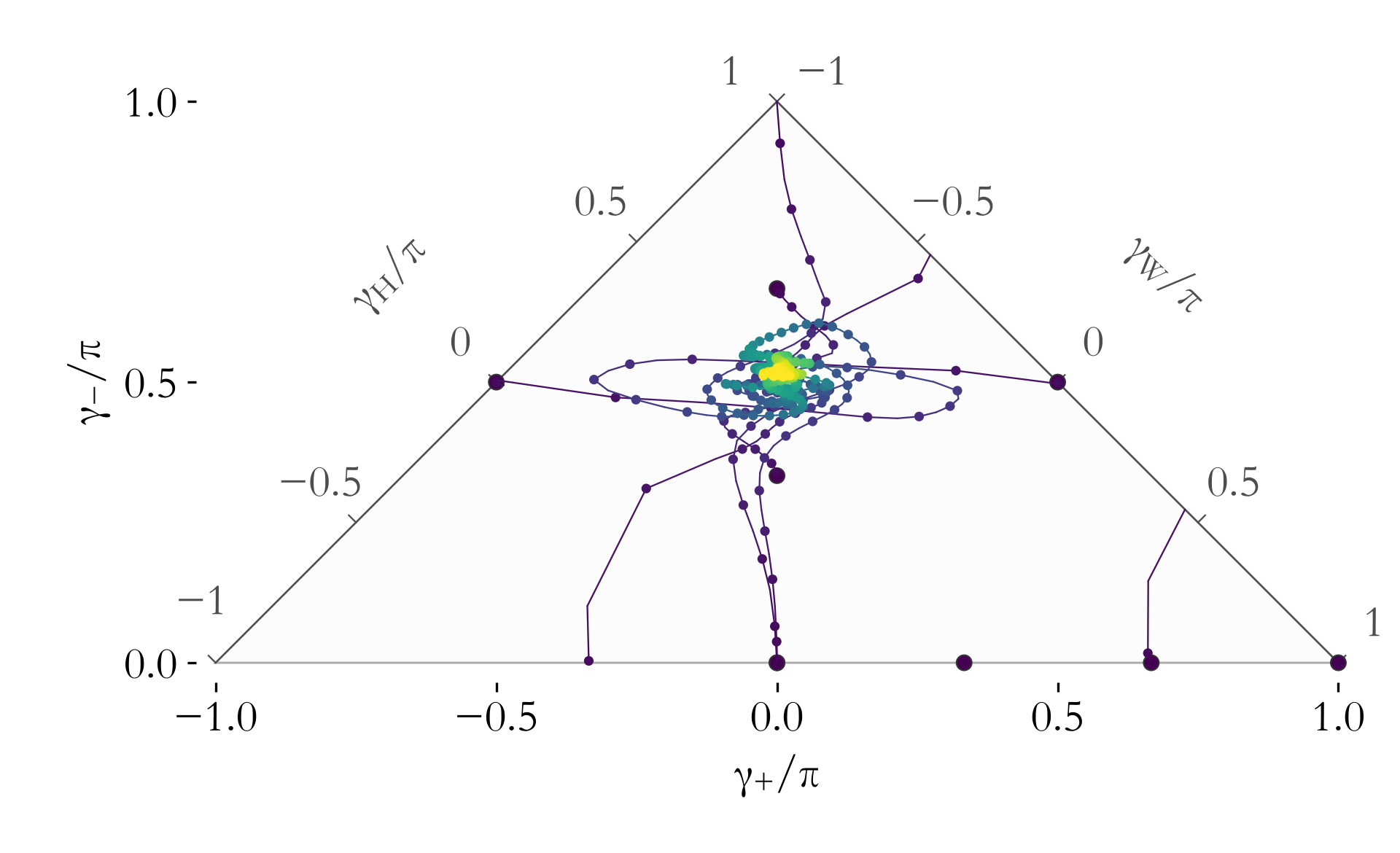}}\hfill
\subfloat[Fully gauged: $g''=2,\, \epsilon = 1$]{\includegraphics[width=0.48\textwidth]{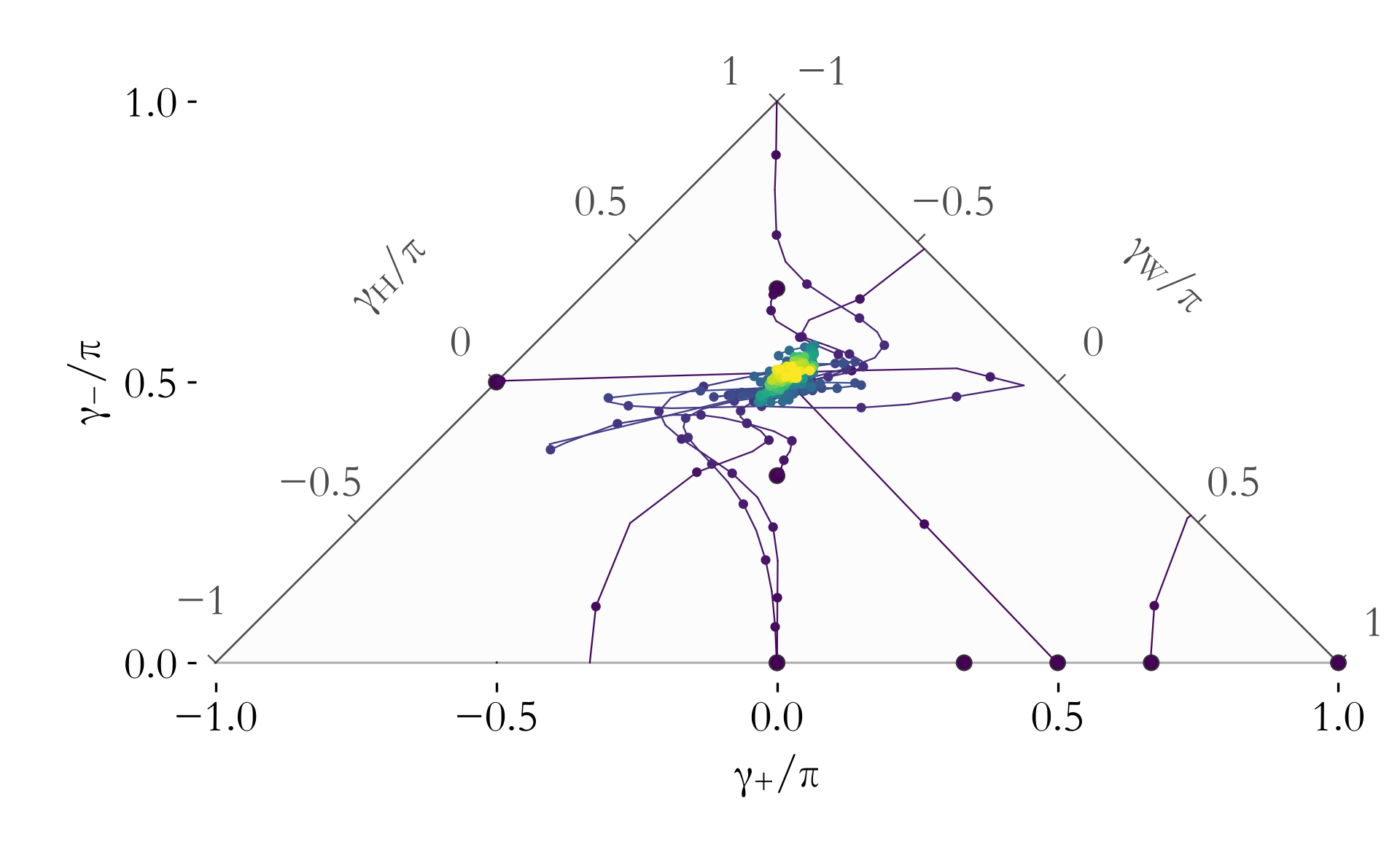}}\\[16pt]
\includegraphics[width=0.5\textwidth]{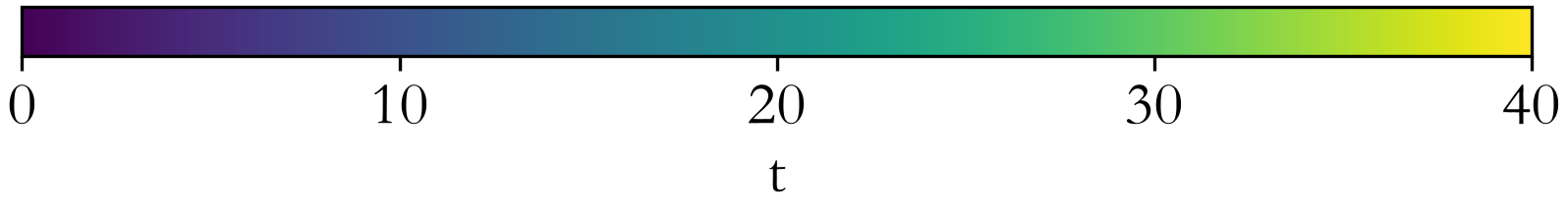}
 \caption{Time-coloured twist evolution for the same six parameter sets as Fig.~\ref{fig:dyn-separation}. Each panel shows ten representative retained histories, selected for visual clarity from the larger ensemble. The horizontal and vertical coordinates are $\gamma_+/\pi$ and $\gamma_-/\pi$; the diagonal scales give $\gamma_H/\pi$ and $\gamma_W/\pi$. After $2\pi$ wrapping of $\gamma_H$ and $\gamma_W$, points with $\gamma_-<0$ are mapped by the simultaneous reversal $(\gamma_+,\gamma_-)\mapsto(-\gamma_+,-\gamma_-)$ into the upper half-domain $\gamma_-\geq0$, $|\gamma_+|+\gamma_-\leq\pi$. Points are shown at equal intervals $\Delta t=1$, with larger markers at the initial twists. Thin lines trace the histories and remain disconnected across periodic or folding cuts. The common colour scale shows time. The examples highlight the distinct angular motion and the common approach to preferred regions, rather than displaying every simulated history. If a trajectory is seen to cross an axis, it wraps around to the negative side of that axis.}
 \label{fig:dyn-twists}
\end{figure*}

The corresponding motion in twist space is illustrated in Fig.~\ref{fig:dyn-twists}. For visual clarity we show only ten representative histories per theory, selected to illustrate the common angular behaviour. We also use the simultaneous twist-reversal symmetry to display the histories in the upper half-domain, mapping samples with $\gamma_-<0$ to $(-\gamma_+,-\gamma_-)$.

We first consider the global theory in Fig.~\ref{fig:dyn-separation}(a). The untwisted configurations, $(\gamma_H,\gamma_W)=(0,0)$, are strongly repulsive, with the cores rapidly moving apart from each of the three initial separations. In contrast, the $(\pi,\pi)$ configurations immediately contract. The response varies across intermediate twists, with $\pi/3$ initially producing outward motion, whereas the $\pi/2$ and $2\pi/3$ examples are attractive. For $d_0=10$, the initially expanding $\pi/3$ configuration reaches a maximum separation and subsequently turns inward. The initial response thus does not always describe the later evolution, although it is a reasonable guide in the global theory. 

Of particular interest are the unequal-twist configurations $(0,\pi)$ and $(\pi,0)$, which remain stationary over the simulated interval. These configurations possess the complementary bilinear structures described in Eq.~\eqref{eq:dumbbell-bilinear-limits}. For $(\gamma_H,\gamma_W)=(0,\pi)$ the family bilinear has a sphaleron-type vacuum pattern while the weak bilinear is asymptotically uniform; the roles are interchanged for $(\pi,0)$. Their persistence thus preserves a connection with the angular structure of the electroweak sphaleron in the global theory. This is also consistent with the vanishing gradient interaction which we come on to discuss in Sec.~\ref{sec:energy-shells}.

The global angular histories in Fig.~\ref{fig:dyn-twists}(a) complement this separation behaviour, with the twists evolving comparatively little. The equal-twist initial configurations remain at $\gamma_-=0$, with some slow drift in the common twist between the angular extremes. The unequal-twist examples remain stationary in the angular plane, as they do in separation. In the absence of either the HF or weak gauge fields, changing the twists requires rearranging the long-range scalar gradients. The global configurations thus remain in approximately the same angular sector of the energy landscape, retaining much of the attractive or repulsive character set by their initial twists. However, the slow common-twist drift shows that these angles are not completely fixed. This suggests a distinction between substantial reorientation and drift along shallow or flat angular directions.

Gauging the electroweak sector changes this pattern, as shown in Fig.~\ref{fig:dyn-separation}(b). The $(0,0)$ configurations remain repulsive, and the $(\pi,\pi)$ configurations remain attractive, but the two unequal-twist cases now behave differently: the $(\pi,0)$ pair contracts, while $(0,\pi)$ is repulsive. Thus the distinction between a twist in the Higgs-family sector and one in the weak sector has a direct dynamical consequence. There are again intermediate configurations which initially expand before turning inward, and it can be seen that the lifetime of initially attractive states is generally increased across the coordinate space. The corresponding twist histories in Fig.~\ref{fig:dyn-twists}(b) show an intermediate pattern, with the weak twist $\gamma_W$ generally varying far more than $\gamma_H$. Most paths follow lines of constant $\gamma_H$. This is consistent with the weak gauge field being able to compensate changes in the weak orientation, while the HF winding still carries a long-range gradient contribution.

The fully gauged theories, shown in Fig.~\ref{fig:dyn-separation}(c)--(f), also admit both initial attraction and repulsion, consistent with the global and electroweak-only cases. The separation evolution is far less rapid for the strongly repulsive and attractive families; note the different vertical scales used for the global and electroweak-only panels. Several initially repulsive configurations turn inward during the simulated interval, while others continue to decelerate. For example, in the $g''=\epsilon=1$ case, the untwisted $d_0=10$ pair expands to $d\simeq14$ before turning inward, while the $(\pi,\pi)$ pair contracts from the outset. The accompanying twist histories in Fig.~\ref{fig:dyn-twists}(c)--(f) make this difference clear. With both winding sectors gauged, both twists undergo substantial evolution, with the trajectories traversing the angular space towards a preferred state. This suggests that angular rearrangement is intimately tied to the separation behaviour.

\subsection{Dynamical attraction and preferred channels}
\label{sec:dynamics-channel}

The fully gauged histories show a common approach to a narrow region around $\gamma_+\simeq0$ and $|\gamma_-|\simeq\pi/2$. Dumbbells with widely different initial twists rapidly move towards this region. In the original basis this corresponds to approximately opposite twists, $\gamma_H\simeq-\gamma_W\simeq\pi/2$, modulo the angular periodicities and simultaneous sign reversal. Note that these are effective angles fitted to the gauge-invariant Higgs-projected magnetic fields; the precise location of the channel should not be interpreted as a unique reconstruction of the fields --- see Appendix \ref{sec:appendix_numerical}. 

We refer to this convergence in twist space as a dynamically attractive channel. The approach need not be monotonic: several evolutions overshoot and oscillate while spiralling inwards over time. In configurations whose turnaround is captured, the approach to this fitted angular region is followed by contraction. Twisted monopole--antimonopole pairs have also shown temporary repulsion and reflection before annihilation in head-on scattering in the adjoint Higgs model~\cite{Vachaspati_2016}.

\begin{figure*}
 \centering
 \includegraphics[width=\textwidth]{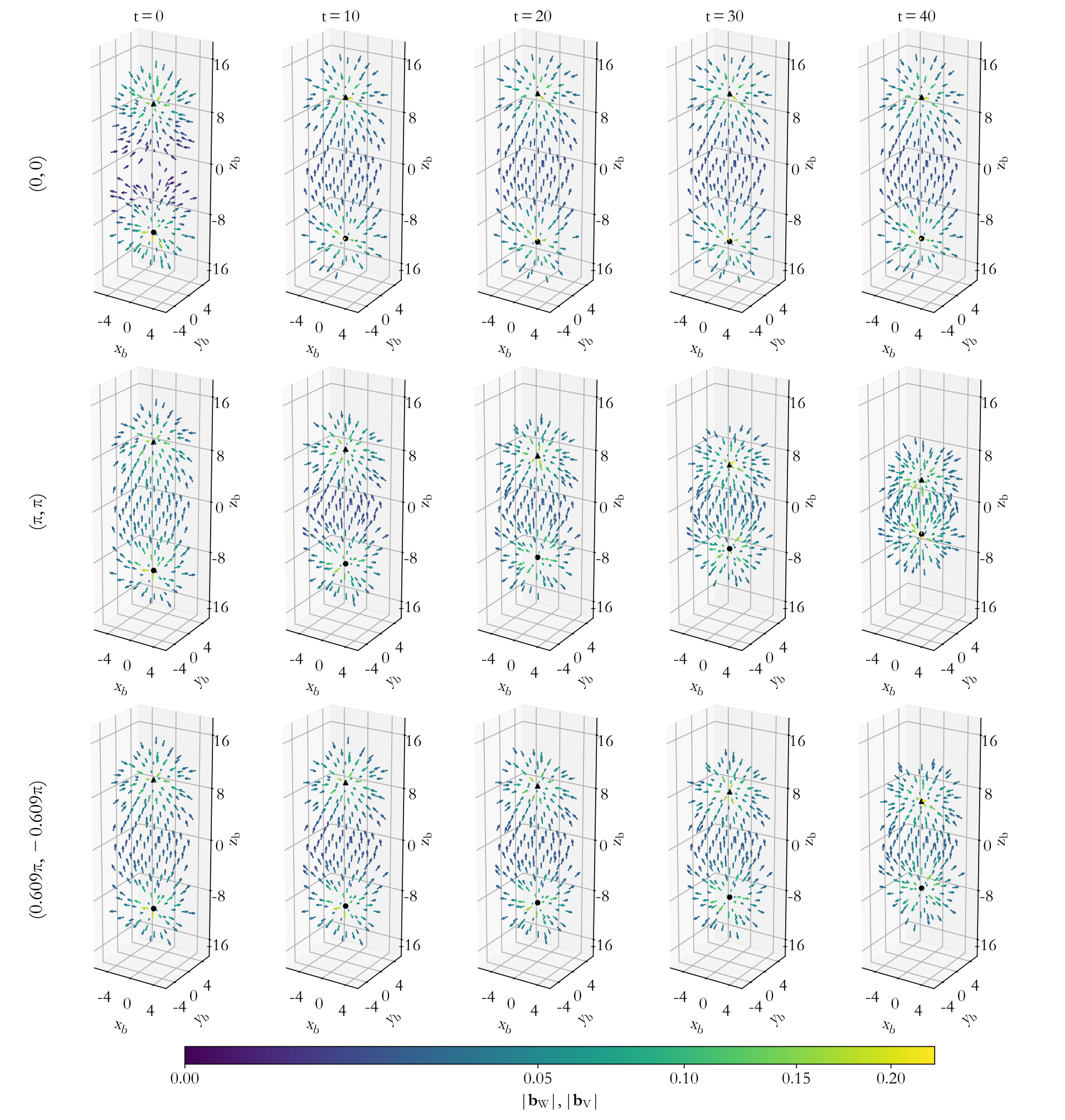}
 \caption{Evolution of the gauge-invariant Higgs-projected magnetic fields $\bm b_W$ and $\bm b_V$, defined by Eq.~\eqref{eq:appendix-projected-magnetic} in Appendix~\ref{sec:appendix_numerical}, for fully gauged dumbbells with $g=g''=\epsilon=1$ and initial separation $d_0=20$. From top to bottom, the initial twists $(\gamma_H,\gamma_W)$ are $(0,0)$, $(\pi,\pi)$ and approximately $(0.609\pi,-0.609\pi)$; the last example is the magnetic-energy minimum of the static ansatz at $d=20$. Columns show $t=0$, $10$, $20$, $30$ and $40$. Both projected fields are overlaid, sampled within a capsule of radius $6$ around the pair. Unit-length arrows indicate direction and colour shows magnitude on the common scale. Black circles and triangles locate the monopole and antimonopole cores, respectively. Times and lengths use the units of Sec.~\ref{sec:model}. The initially untwisted pair shows an early reorientation of the inter-core magnetic structure while the cores remain widely separated.}
 \label{fig:dumbb-mag-fields}
\end{figure*}

Figure~\ref{fig:dumbb-mag-fields} gives a spatial view of the magnetic readjustment for $g=g''=\epsilon=1$ and $d_0=20$. We compare the initially untwisted and $(\pi,\pi)$ configurations with a pair initialised at the magnetic-energy minimum of the ansatz at this separation, $(\gamma_H,\gamma_W)\simeq(0.609\pi,-0.609\pi)$. This last choice has $\gamma_+=0$ and a finite relative twist; its energetic origin is examined in Sec.~\ref{sec:energy-fully-gauged}.

The early reorientation is particularly clear in the initially untwisted example. By $t=10$, the field pattern between the cores has become predominantly longitudinal and resembles that of the initial magnetic-minimum configuration. The cores remain widely separated and initially move apart. The magnetic readjustment therefore precedes appreciable contraction, since the outward motion must first decelerate. The $(\pi,\pi)$ projected fields likewise approach the magnetic-minimum structure as their magnitude decreases to a similar value. Their initially larger longitudinal field is consistent with the larger initial acceleration towards collapse.

The gauge coupling $g''$ affects both the separation response and the approach to this channel. At $g''=g=1$, the $(\pi,0)$ and $(0,\pi)$ separation histories are indistinguishable. Changing the relative gauge couplings separates these histories. For $g''=0.5$ and $d_0=10$, the $(\pi,0)$ configuration contracts rapidly, while $(0,\pi)$ initially expands and remains a resolved pair at $t=40$. For $g''=2$, it is the $(\pi,0)$ configuration which initially expands, with $(0,\pi)$ contracting from the outset. The repulsion of the untwisted $d_0=10$ pair is larger for $g''=0.5$ than for $g''=1$ or $2$, whereas the maximally twisted $(\pi,\pi)$ pair reaches the stopping separation sooner when $g''=0.5$. In twist space, the unequal-coupling examples show broader, more oscillatory approaches than the equal-coupling cases, with the dynamically attractive channel slightly perturbed from $\gamma_+=0$. Changing $g''$ therefore modifies the paths and timescales while preserving the magnetic alignment.

The dependence on the charged scalar mass can be seen by comparing the $g''=1$ cases with $\epsilon=1$ and $2$. The separation histories in Fig.~\ref{fig:dyn-separation}(c) and (d) are very similar, as are the angular trajectories in Fig.~\ref{fig:dyn-twists}. Changing $M_{H^\pm}/M_h$ thus appears to have little effect on the dumbbell dynamics.

\subsection{Long-lived configurations}
\label{sec:dynamics-long-lived}

The separation histories also identify configurations whose approach is strongly delayed relative to the rapidly contracting cases at the same $d_0$. For example, the untwisted $d_0=10$ configurations remain resolved throughout $0\leq t\leq40$ in all four fully gauged theories, whereas the corresponding $(\pi,\pi)$ configurations reach the stopping separation much earlier. In the $g''=\epsilon=1$ case the former still has $d\simeq6.6$ at $t=40$, after its initial repulsion, while the latter reaches the stopping threshold at $t\simeq8.5$. The $g''=0.5$, $(0,\pi)$ example provides another example of delayed contraction. At larger $d_0$, many more configurations remain separated at the end of the runs, even when their motion is inward throughout. Of course this also reflects the larger initial separation and the finite duration of our simulations.

Here long-lived refers to persistence relative to configurations with the same initial separation. The initial expansion and subsequent attraction of several fully gauged states do not demonstrate a bound state at a preferred separation. Likewise, the stationary global $(\pi,0)$ and $(0,\pi)$ histories establish persistence for these initial conditions, but do not demonstrate stability against perturbations.

Repulsion and the possibility of reorientation are highly relevant to the evolution of a population of defects. Studies by Patel and Vachaspati have demonstrated the dependence of the magnetic structure and annihilation times of electroweak dumbbells on relative twists~\cite{PatelStructure,Patel2024}. Simulations by Urrestilla et al. of a generalised electroweak model showed that dumbbell segments could shrink or join into longer structures, with network persistence depending on the couplings~\cite{Urrestilla2002}. Interactions with neighbouring defects can therefore change the fate inferred from an isolated pair. In the present model, the coexistence of attractive and repulsive initial orientations suggests that encounter rates, the number of interacting partners, and annihilation could depend on the distribution and evolution of the twists, which would be fundamental degrees of freedom in a network of such defects. Establishing the resulting network behaviour remains the topic of future work.

A phenomenologically interesting extension of the electroweak-only case is a softly broken Higgs-family symmetry. The exact global symmetry has massless scalar modes~\cite{battye2011vacuum}, and soft symmetry breaking provides a way to make these massive in the 2HDM~\cite{branco2012theory,Ferreira2023Soft}. This would also alter the orientational energies and the long-range interactions responsible for the behaviour seen here. However, for sufficiently small breaking, competition between the repulsive configurations of the symmetric theory and the preference for particular family orientations could produce further stages of reorientation and annihilation in a network, possibly leading to very long-lived states. While the results presented here only concern the exact $\mathrm{SO}(3)\hf$-symmetric theory, the repulsive electroweak-only evolutions motivate this as an avenue for further investigation.

\section{Energy landscapes and dynamical interpretation}
\label{sec:energy-landscapes}

We now examine the static energy of our ansatz to interpret the evolution in Sec.~\ref{sec:dynamics}. We first compare the long-range shell energies of the global and electroweak-only configurations with those of two isolated monopoles. For the fully gauged theory, we examine the angular minima and separation dependence of the finite energy landscape. Finally, we derive an angular model which explains the competing contributions and their relation to the observed dynamics.

We separate the static energy into scalar-gradient, weak magnetic, family magnetic and scalar-potential contributions,
\begin{equation}\label{eq:static-energy-components}
 E=E_D+E_{B_W}+E_{B_V}+E_{\mathrm{pot}}\,,
\end{equation}
where
\begin{equation}\label{eq:static-component-integrals}
 \begin{aligned}
 E_D&=\int\dd^3x\,(D_i\Phi)^\dagger D_i\Phi\,,\\
 E_{B_W}&=\frac14\int\dd^3x\,W_{ij}^aW_{ij}^a\,,\\
 E_{B_V}&=\frac14\int\dd^3x\,V_{ij}^aV_{ij}^a\,,\\
 E_{\mathrm{pot}}&=\int\dd^3x\,V(\Phi)\,.
 \end{aligned}
\end{equation}
All quantities use the dimensionless conventions of Sec.~\ref{sec:model}. The static ansatz has $Y_i=0$, so there is no hypercharge magnetic contribution.

\subsection{Shell energies}
\label{sec:energy-shells}

In the global and electroweak-only theories, an ungauged winding leaves a long-range scalar-gradient contribution and the isolated monopole, and dumbbell, energies therefore grow with the infrared cutoff. To compare a monopole--antimonopole pair with two isolated monopoles, we consider a spherical shell centred at the pair midpoint, of radius $r\gg d$ and thickness $\Delta r\ll r$. We define the shell excess by
\begin{equation}\label{eq:shell-excess}
 \Delta E_{\mathrm{shell}}
 =E_{\mathrm{DB,shell}}-2E_{\mathrm{M,shell}}\,,
\end{equation}
where $E_{\mathrm{M,shell}}$ is the leading shell energy of a single isolated monopole; the antimonopole gives the same contribution.

The leading terms follow by taking $k\to1$ and $k_+\to0$, together with the asymptotic connection for the active gauge sector in the electroweak-only theory. The scalar gradient density scales as $r^{-2}$, leaving a shell energy proportional to $\Delta r$. Each isolated monopole contributes $2\pi\Delta r$ in the global theory and $\pi\Delta r$ in the electroweak-only theory. The vacuum potential vanishes, while the electroweak magnetic shell energy is sub-leading at large $r$. With the normalisation
\begin{equation}\label{eq:shell-normalisation}
 \widehat{\Delta E}_{\mathrm{shell}}
 =\frac{\Delta E_{\mathrm{shell}}}{(4\pi/3)\Delta r}\,,
\end{equation}
the angular integrals give
\begin{equation}\label{eq:global-shell-excess}
 \widehat{\Delta E}_{\mathrm{shell}}^{\mathrm G}
 =\cos\gamma_-(2\cos\gamma_+-\cos\gamma_-)\,,
\end{equation}
and
\begin{equation}\label{eq:ew-shell-excess}
 \widehat{\Delta E}_{\mathrm{shell}}^{\mathrm{EW}}
 =\cos\gamma_H+\frac14\sin^2\gamma_- -\frac12\,.
\end{equation}
The electroweak-only expression uses the retained weak connection and the longitudinal assignment of Sec.~\ref{sec:ansatz}.

Positive shell excess means that the paired field carries more long-range gradient energy than the two isolated fields, while negative excess means that the paired field is energetically favoured in this comparison. Although the leading shell coefficient is independent of $d$, the extent of the far field changes with separation. Splitting the interaction energy at $r=\alpha d$, with $\alpha\gg1$ and infrared cutoff $L>\alpha d$, gives 
\begin{equation}
 \Delta E(d;L) \simeq \Delta E_{\mathrm{in}}(d;\alpha)
 +\frac{4\pi}{3}(L-\alpha d)
       \widehat{\Delta E}_{\mathrm{shell}}\,,
\end{equation}
with the force then given by
\begin{equation}
 -\partial_d\Delta E \simeq-\partial_d\Delta E_{\mathrm{in}}
 +\frac{4\pi\alpha}{3}\widehat{\Delta E}_{\mathrm{shell}}\,,
\end{equation}
where $\Delta E_{\mathrm{in}}$ is the interaction energy inside $r=\alpha d$. The control parameter $\alpha$ has been introduced simply to indicate the spatial region in which the above expressions for the shell energy are a good approximation. Provided the inner contribution is sub-dominant and does not reverse the sign of the shell term, positive excess favours repulsion and negative excess favour attraction. We shall show below that the agreement with the separation behaviour, away from $\widehat{\Delta E}_{\mathrm{shell}}=0$ in the global and electroweak-only theories support this interpretation.

\begin{figure*}
 \centering
 \subfloat[Global]{\includegraphics[width=0.50\textwidth]{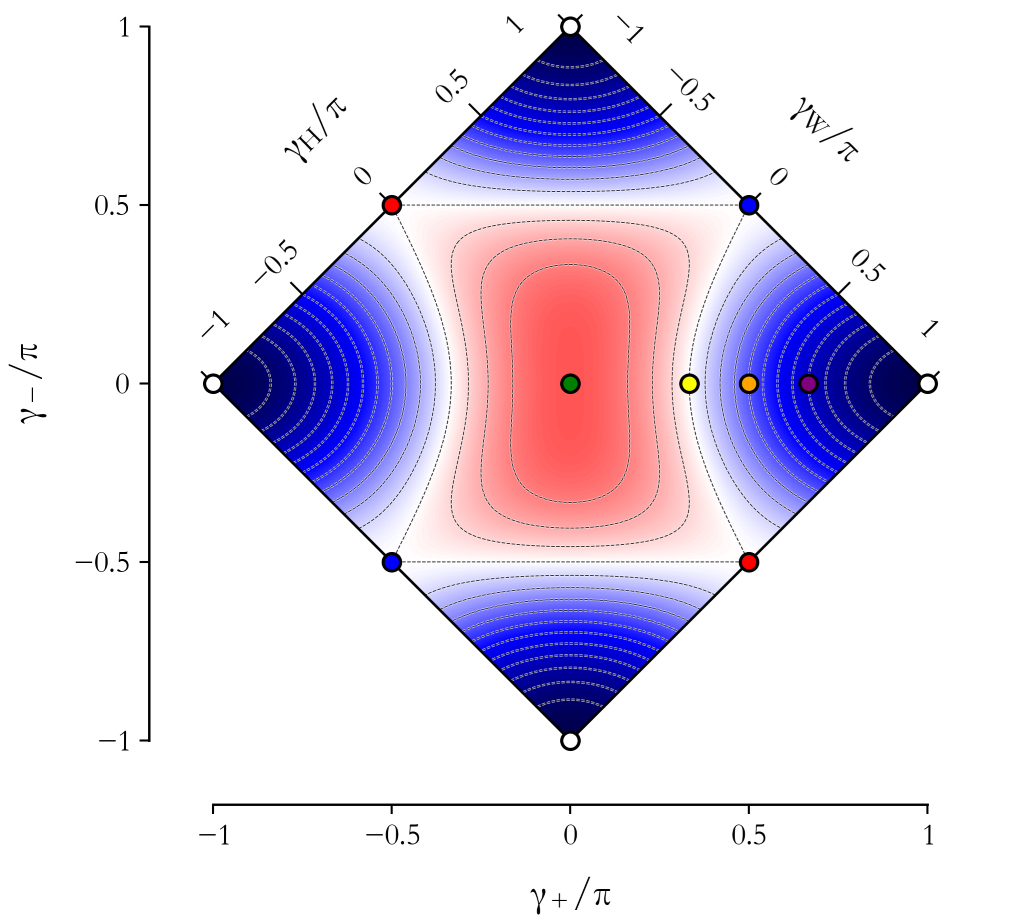}}\hfill
 \subfloat[Electroweak-only]{\includegraphics[width=0.50\textwidth]{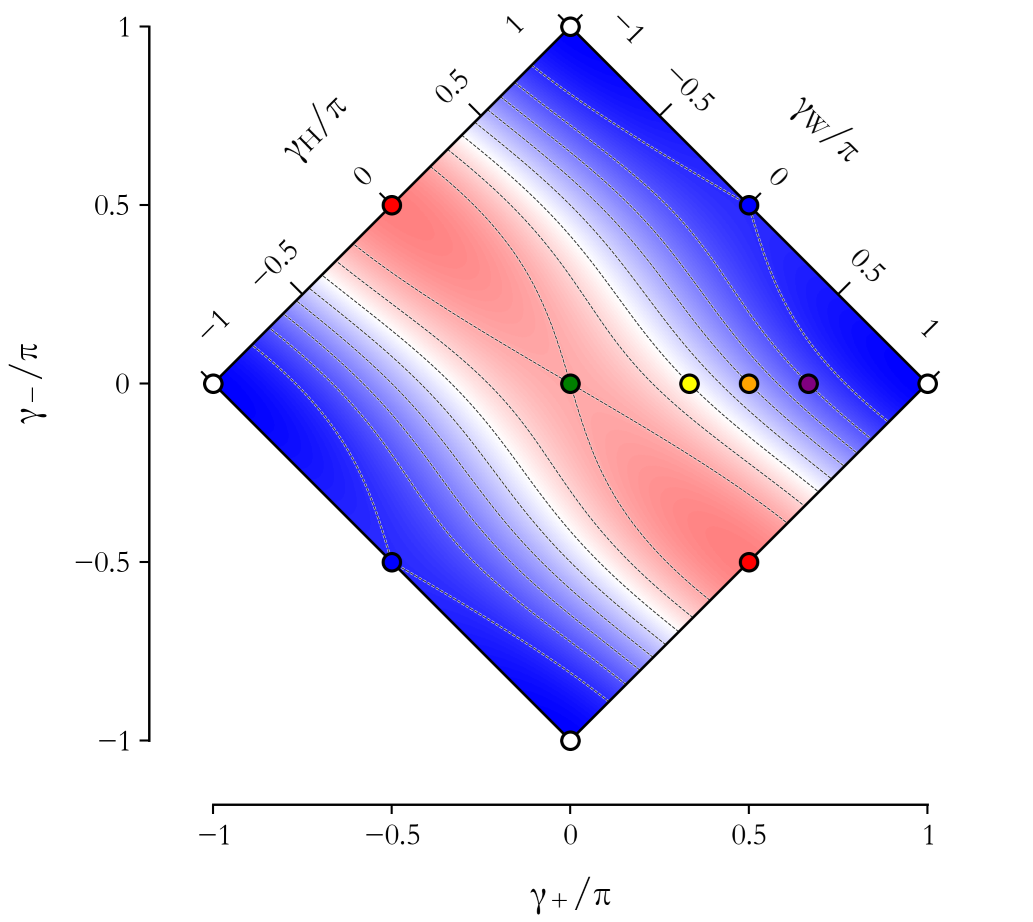}}\\[8pt]
 \includegraphics[width=0.65\textwidth]{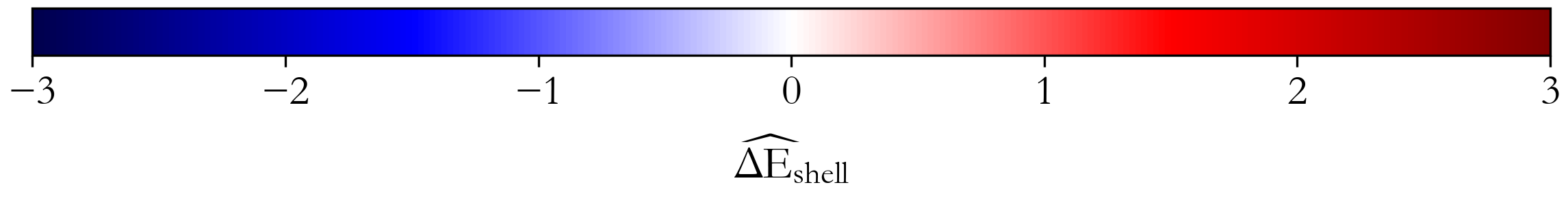}\\
 \includegraphics[width=\textwidth]{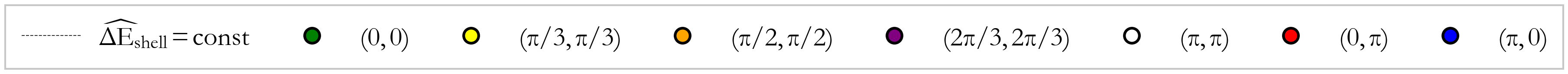}\\
 \caption{Leading far-shell scalar gradient excess of (a) the global and (b) the electroweak-only dumbbell ansatz, given by Eqs.~\eqref{eq:global-shell-excess} and \eqref{eq:ew-shell-excess}. The pair energy in a shell of radius $r\gg d$ and thickness $\Delta r\ll r$ is compared with the sum of the isolated monopole and antimonopole energies in the same shell, using the normalisation in Eq.~\eqref{eq:shell-normalisation}. Positive and negative values denote an excess and a deficit relative to these isolated fields. Both panels share a colour scale; dashed curves are constant-value contours. The axes show $\gamma_+/\pi$ and $\gamma_-/\pi$, with diagonal scales for $\gamma_H/\pi$ and $\gamma_W/\pi$. Coloured markers identify selected simulated initial twists.}
 \label{fig:shell-energies}
\end{figure*}

The global result is shown in Fig.~\ref{fig:shell-energies}(a). The untwisted configuration has $\widehat{\Delta E}_{\mathrm{shell}}^{\mathrm G}=1$, consistent with its repulsive evolution, while the attractive $(\pi,\pi)$ configuration has the minimum value $-3$. Along the equal-twist line, $\gamma_H=\gamma_W=\gamma$, the excess reduces to $2\cos\gamma-1$. The $\pi/2$ and $2\pi/3$ cases therefore have negative excess, in agreement with their contraction in Fig.~\ref{fig:dyn-separation}(a). The unequal-twist configurations $(\pi,0)$ and $(0,\pi)$ have zero leading excess and remain approximately stationary over the simulated interval. The absence of this leading excess is consistent with their persistence, although it does not establish equilibrium or stability.

The same landscape also helps interpret the limited global twist motion. Changing the twists generally changes the gradient energy over distant shells, requiring rearrangement of an extended scalar field. The contours identify directions that preserve the leading coefficient. The unequal-twist configurations are also stationary points of its angular dependence, which may explain their observed stationarity. The equal-twist $\pi/3$ configurations illustrate the role of angular drift. Although their initial leading excess is zero the measured increase of $\gamma_+$ along $\gamma_-=0$ takes them towards negative shell excess. For $d_0=10$, this drift accompanies initial expansion followed by infall. The initial motion requires contributions beyond the leading shell coefficient, while the subsequent drift follows a direction of decreasing ansatz shell energy.

The electroweak-only landscape in Fig.~\ref{fig:shell-energies}(b) retains positive excess for $(0,0)$ and negative excess for $(\pi,\pi)$, now with values $1/2$ and $-3/2$. More significantly, it distinguishes the two unequal-twist configurations: the excess is $-5/4$ for $(\pi,0)$ and $3/4$ for $(0,\pi)$. These signs agree with the contraction of the former and repulsion of the latter in Fig.~\ref{fig:dyn-separation}(b). The equal-twist $\pi/2$ and $2\pi/3$ cases again have negative excess, whereas $\pi/3$ has zero leading excess, consistent with the observed minor twist evolution.

Gauging the weak sector also makes weak reorientation less costly. The main angular dependence of Eq.~\eqref{eq:ew-shell-excess} is through $\cos\gamma_H$, with a smaller dependence on the relative twist. Its contours lie approximately along lines of constant $\gamma_H$, consistent with the paths in Fig.~\ref{fig:dyn-twists}(b). The weak connection compensates much of the gradient associated with changing $\gamma_W$, while changing the family orientation still rearranges a global winding. This accounts qualitatively for the greater weak-twist motion and the persistence of distinct attractive and repulsive evolutions.

\subsection{Finite energy landscape}
\label{sec:energy-fully-gauged}

\begin{figure*}
 \centering
 \includegraphics[width=\textwidth]{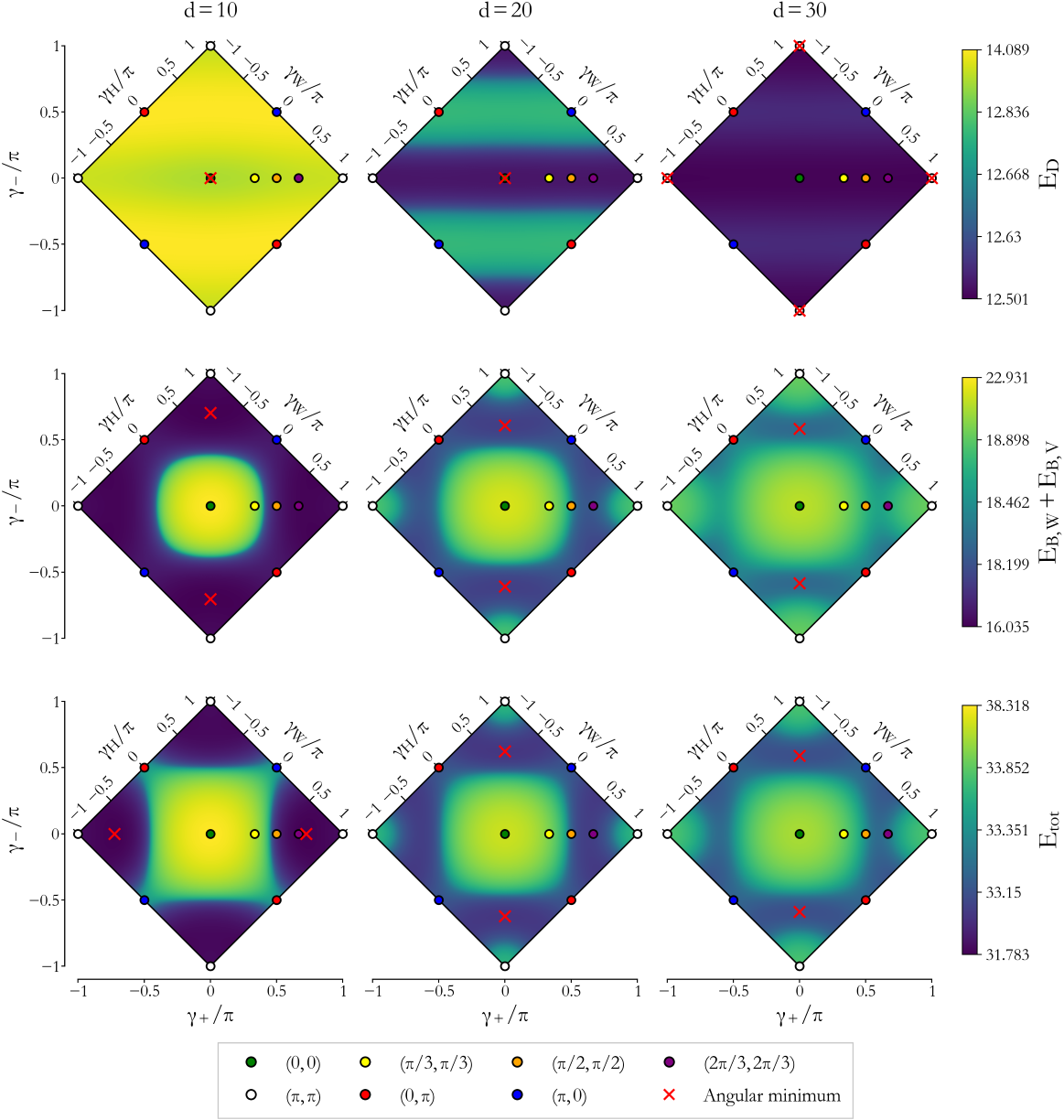}
 \caption{Dumbbell static energies for $g=g''=\epsilon=1$. Columns show separations $d=10$, $20$ and $30$. Rows show the scalar gradient energy $E_D$, the combined magnetic energy $E_B=E_{B_W}+E_{B_V}$, and the total $E_{\mathrm{tot}}$, including the scalar potential. Note that the colour scales are not linear. Each row shares an inverse sinh colour scale across the three separations to make the angular structure visible. Apparent sharp colour gradients reflect this plotting choice. Red crosses mark the lowest angular minima and their periodic copies. Coloured circles identify a selection of initial twists, in $(\gamma_H,\gamma_W)$ coordinates. The axes give $\gamma_+/\pi$ and $\gamma_-/\pi$, with diagonal scales for $\gamma_H/\pi$ and $\gamma_W/\pi$.}
 \label{fig:gauge_energy}
\end{figure*}

We now consider the fully gauged theory, taking $g=g''=\epsilon=1$ as a representative example. Both asymptotic scalar winding contributions are compensated by the gauge fields. Figure~\ref{fig:gauge_energy} shows the resulting finite energies at $d=10$, $20$ and $30$, separating the scalar-gradient and combined magnetic contributions from the total. We evaluate these energies on the same lattice on which we simulate the configurations, as detailed in Appendix~\ref{sec:numerical-lattice}.

The scalar-gradient energy favours equal twists, with a shallow dependence along $\gamma_-=0$ and its periodic copies. The magnetic energy instead favours $\gamma_+=0$ with a non-zero relative twist. At $d=20$, its minimum has $|\gamma_-|/\pi\simeq0.609$, giving the orientation used in the third row of Fig.~\ref{fig:dumbb-mag-fields}; at $d=10$ it lies at $|\gamma_-|/\pi\simeq0.705$. The competition between these components changes the preferred branch of the total energy. At $d=10$, the total minimum lies on $\gamma_-=0$ at $|\gamma_+|/\pi\simeq0.725$, while for  $d=20$ and $30$ it lies on $\gamma_+=0$, with $|\gamma_-|/\pi\simeq0.623$ and $0.590$, respectively. A local minimum on the opposite-twist branch remains at the smaller separation.

The preference for $\gamma_+\simeq0$ and finite relative twist provides an energetic interpretation of the dynamically attractive channel in Sec.~\ref{sec:dynamics-channel}. With both sectors gauged, the fields can reorient towards this region, as seen in Fig.~\ref{fig:dyn-twists}. The early magnetic readjustment in Fig.~\ref{fig:dumbb-mag-fields} gives a spatial view of this process: both the initially untwisted and maximally twisted pairs develop an inter-core magnetic pattern resembling that of the magnetic-minimum configuration before contracting. The measured channel near $|\gamma_-|\simeq\pi/2$ does not coincide exactly with either static minimum, however. Kinetic motion and radiation can shift the evolving fields away from the configurations described by the static ansatz. Nevertheless, the agreement between the static landscapes and observed evolution supports the ansatz as an approximate description of the interacting defects.

To examine the distinct initial separation behaviour, we evaluate the slope of the total dumbbell energy with respect to the separation,
\begin{equation}\label{eq:separation-slope}
 \mathcal S_{\mathrm{tot}}(d;\gamma_H,\gamma_W)
 =\left.\frac{\partial E^{DB}_{\mathrm{tot}}}{\partial d}
   \right|_{\gamma_H,\gamma_W}\,.
\end{equation}
A positive slope favours decreasing separation and a negative slope favours increasing separation.

\begin{figure}
 \centering
 \includegraphics[width=\columnwidth]{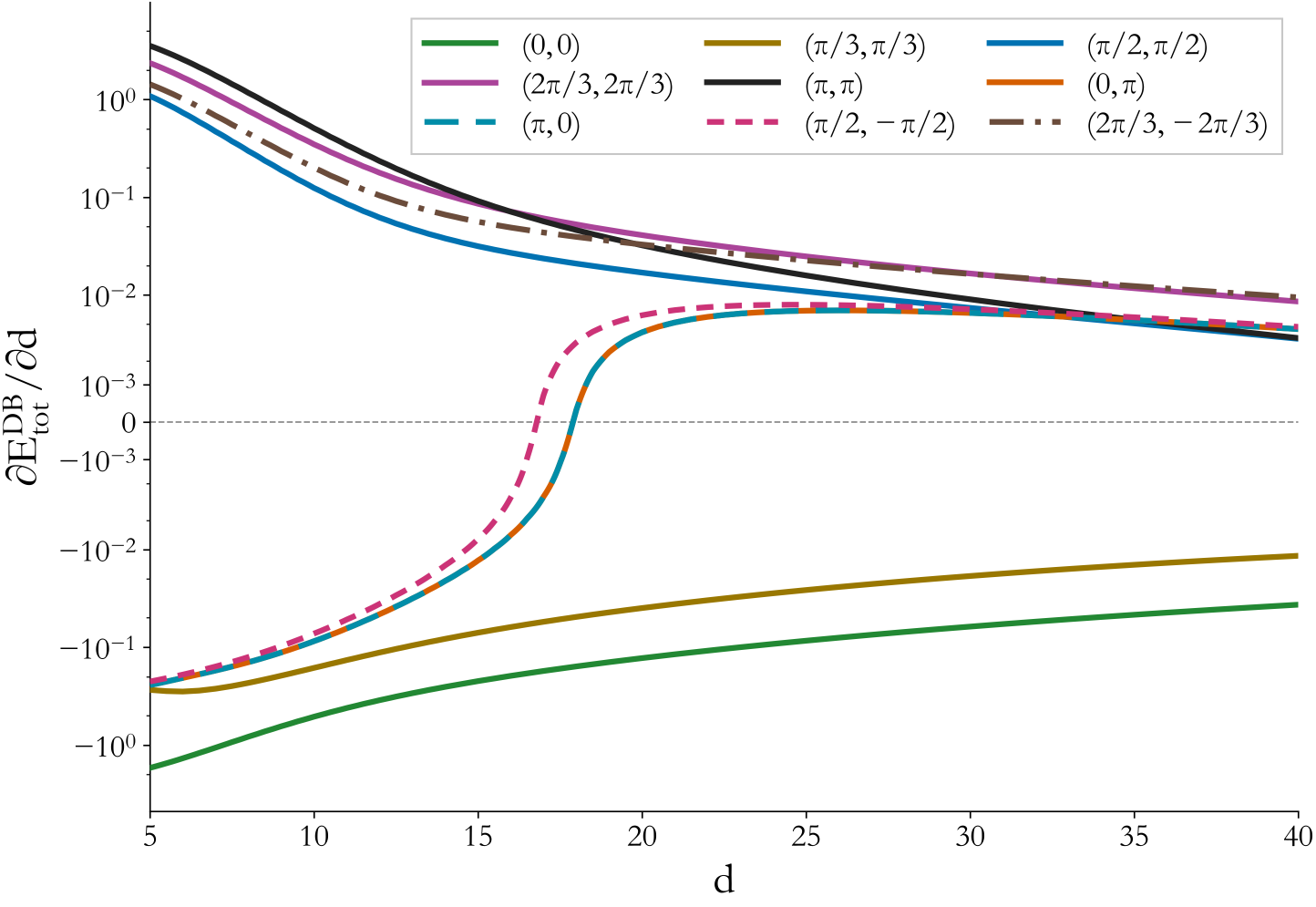}
 \caption{Separation slope $\mathcal S_{\mathrm{tot}}$ of the total dumbbell energy, defined by Eq.~\eqref{eq:separation-slope}, for nine fixed twists and $g=g''=\epsilon=1$. Positive values favour decreasing $d$ and negative values favour increasing $d$ in this static comparison. Second-order finite differences use $\Delta d=0.5$. The vertical axis uses an asinh scale of width $10^{-3}$ in slope units. Zeros identify stationary points at fixed twists.}
 \label{fig:gauge_int_ft}
\end{figure}

The slopes in Fig.~\ref{fig:gauge_int_ft} agree with much of the early motion in Fig.~\ref{fig:dyn-separation}(c). The untwisted and equal-twist $\pi/3$ configurations have negative slopes and initially expand, while the equal-twist $\pi/2$, $2\pi/3$ and $\pi$ configurations have positive slopes and initially contract. As the twists evolve, the dumbbell moves into an angular region with a preference for contraction, hence why initially expanding fully gauged configurations are found to turn inward.

The mixed-twist configurations $(\pi,0)$ and $(0,\pi)$ show how quickly the fixed initial-twist comparison can lose relevance. At $d_0=10$ their slopes are negative, while the measured separations contract. Both fitted twists have already changed substantially by $t\simeq2$, when the separation is approximately unchanged. Their contraction is consistent with rapid angular reorientation, opposing any initial motion associated with their initial twists. Likewise, a zero of a fixed-twist slope identifies a stationary separation only on that angular slice; it does not establish a stationary evolving dumbbell when the twists are free to change.

\subsection{Analytic energies and angular model}
\label{sec:energy-analytic}

We can understand the contrasting component minima by separating the magnetic from the scalar-gradient contributions. In the vacuum, both connections in unitary gauge reduce to $c_i\widehat e_3$, with $c_i$ given by Eq.~\eqref{eq:longitudinal-choice}. Their action on the scalar cancels, while their curvature gives a magnetic contribution.

Throughout this calculation we use the symmetric connection given by Eq.~\eqref{eq:longitudinal-choice}. The resulting magnetic energy and angular minimum are thus properties of the ansatz and not a relaxed monopole-antimonopole interaction potential.

Using the angular combinations
\begin{equation}\label{eq:magnetic-angular-variables}
 C=\cos\gamma_+\cos\gamma_-\,,\qquad
 S=\sin\gamma_+\cos\gamma_-\,,
\end{equation}
the common connection can be written as
\begin{equation}\label{eq:vacuum-common-connection}
 \begin{aligned}
 c_i\dd x^i={}&\bigl[1+\cos\theta_1\cos\theta_2-C\sin\theta_1\sin\theta_2\bigr]\dd\varphi\\
 &-S\sin\theta_2\,\dd\theta_1\,.
 \end{aligned}
\end{equation}

This retains the full two-centre geometry, with the twist dependence carried by $C$ and $S$.

Since the vacuum connections point along a common internal direction, their non-Abelian commutators vanish in unitary gauge. Differentiating the common connection gives
\begin{equation}\label{eq:vacuum-connection-curvature}
 \begin{aligned}
 &g\mathcal R_W^{ba}\widetilde W_{ij}^b\\
 &\quad=\widehat e_3^a\Bigg[
 -\left(\frac{\cos\theta_2}{r_1^2}
       +\frac{C\cos\theta_1}{r_1r_2}\right)
       (\widehat{\bm\theta}_1\wedge\widehat{\bm\varphi})_{ij}\\
 &\qquad-\left(\frac{\cos\theta_1}{r_2^2}
       +\frac{C\cos\theta_2}{r_1r_2}\right)
       (\widehat{\bm\theta}_2\wedge\widehat{\bm\varphi})_{ij}\\
 &\qquad+\frac{S\cos\theta_2}{r_1r_2}
       (\widehat{\bm\theta}_1\wedge\widehat{\bm\theta}_2)_{ij}
       \Bigg]\,,
 \end{aligned}
\end{equation}
Here $\widetilde W_{ij}^a$ is the field strength of $\widetilde W_i^a$, and $(\bm u\wedge\bm v)_{ij}=u_iv_j-u_jv_i$. The polar unit vectors are centred on their respective cores and share the azimuthal unit vector. The same expression gives $g''\mathcal R_H^{ba}\widetilde V_{ij}^b$ in the HF sector.

The two sectors therefore share the same spatial curvature, with their respective inverse gauge couplings. With matching core cut-offs, their combined vacuum magnetic energy is
\begin{equation}\label{eq:vacuum-magnetic-energy}
 E_B^{\mathrm{vac}}={}\frac14\left(g^{-2}+g''^{-2}\right)\int\dd^3x\,
   (\partial_i c_j-\partial_j c_i)^2\,.
\end{equation}
Under contraction of the spatial indices in Eq.~\eqref{eq:vacuum-connection-curvature}, the term proportional to $S$ is orthogonal to the two terms containing $\widehat{\bm\varphi}$. Hence, the squared curvature contains terms proportional to $1$, $C$, $C^2$ and $S^2$.

We now square the curvatures and integrate in two-centre coordinates, using $r_1/r_2=\sin\theta_2/\sin\theta_1$. After performing the azimuthal integral, the volume element is $(2\pi/d)r_1^2r_2^2\,\dd\theta_1\dd\theta_2$, with $0<\theta_1<\theta_2<\pi$. Subtracting the isolated squared field energies from the pair energy retains the interference terms. This vacuum approximation extends the asymptotic fields into the cores, where their magnetic energy density is singular. Therefore, we exclude spheres of radius $\delta$ around both cores and evaluate the pair and isolated energies over the same remaining domain. Subtracting the isolated self-energies before taking $\delta\to0$ leaves the separation as the only length scale in this vacuum calculation. Rescaling the spatial coordinates by $d$ therefore extracts an overall $d^{-1}$. The remaining dimensionless integrals give
\begin{equation}\label{eq:vacuum-magnetic-interaction}
 \begin{aligned}
 \Delta E_B^{\mathrm{vac}}&=\frac{A}{d}
       \left[-2+4C+6C^2+S^2\right]\,,\\
 A&=\frac{\pi^3}{8}\left(g^{-2}+g''^{-2}\right)\,.
 \end{aligned}
\end{equation}
Completing the square, $4C+6C^2+S^2=6(C+1/3)^2+S^2-2/3$, shows that the vacuum magnetic minimum has $C=-1/3$ and $S=0$. One representative of this minimum is $\gamma_+=0$ with $|\gamma_-|=\arccos(-1/3)\simeq0.608\pi$. This gives a leading estimate of the preferred magnetic orientation of the ansatz.

The scalar-gradient contribution remains where the profiles depart from their vacuum values. Restoring the gauge profiles leaves a difference between the longitudinal connections,
\begin{equation}\label{eq:gradient-longitudinal-difference}
 \begin{aligned}
 &\left(\ell_{Hi}^3+g''\mathcal R_H^{b3}V_i^b\right)
 -\left(\ell_{Wi}^3+g\mathcal R_W^{b3}W_i^b\right)\\
 &\quad=\left[1-\frac{h(r_1)h(r_2)+H(r_1)H(r_2)}{2}\right]
       (\ell_{Hi}^3-\ell_{Wi}^3)\,,\\
 &\sum_i(\ell_{Hi}^3-\ell_{Wi}^3)^2
   =4\sin^2\gamma_-\frac{\rho^2}{r_1^2r_2^2}\,.
 \end{aligned}
\end{equation}
where $\rho$ is the cylindrical radius.

For well-separated cores, we first consider a neighbourhood of core 1 with $r_1=s\ll d$, $r_2\simeq d$ and $\theta=\theta_1$. The distant profiles approach their vacuum values, so $F_1\simeq k(s)$ and $F_+\simeq e^{2\ii\gamma_-}k_+(s)$, while the gauge-profile products reduce to $h(s)$ and $H(s)$. The ordinary profile derivatives have no twist dependence in this approximation.

The longitudinal contribution to the scalar gradient density is $(|F_1|^2+|F_+|^2)/8$ times the squared connection difference in Eq.~\eqref{eq:gradient-longitudinal-difference}. Since $\rho=s\sin\theta$, its geometrical factor reduces to $\rho^2/(r_1^2r_2^2)\simeq\sin^2\theta/d^2$, giving
\begin{equation}\label{eq:local-longitudinal-gradient}
 \mathcal E_D^{\mathrm{long}}\simeq{}
 \frac{k^2+k_+^2}{2d^2}
 \left(1-\frac{h+H}{2}\right)^2\sin^2\gamma_-\sin^2\theta\,,
\end{equation}
with the profiles evaluated at $s$. Integrating with $\dd^3x=s^2\dd s\,\dd\Omega$, using $\int\sin^2\theta\,\dd\Omega=8\pi/3$, and adding the contribution from the other core gives the first term in Eq.~\eqref{eq:gradient-profile-coefficient}.

The transverse weak and family connections mix the scalar components. Their contributions to the same components of $D_i\Phi$ therefore interfere when its norm is squared. Both $k$ and $k_+$ are non-zero within an individual core, so this interference survives even when the charged profiles of the two cores have negligible overlap. Retaining the relative core phase and expanding the winding connections about each core gives the twist-dependent contribution
\begin{equation}\label{eq:local-transverse-interference}
 \left\langle\delta\mathcal E_D^{\mathrm{cross}}\right\rangle_\Omega\simeq-\frac{4}{3d^2}kk_+(1-h)(1-H)\sin^2\gamma_-\,,
\end{equation}
where the brackets denote the average over solid angle. Angular integration and the sum over both cores give a factor of $8\pi$, producing the coefficient $-32\pi/3$ of the interference integral. This is the second term in Eq.~\eqref{eq:gradient-profile-coefficient}. The separate weak and family transverse squares have no twist dependence after spherical averaging at this leading order.

Combining these contributions gives the leading twist-dependent term in the well separated expansion, 
\begin{equation}\label{eq:gradient-angular-expansion}
 E_D=D_0(d)+\frac{B}{d^2}\sin^2\gamma_-+o(d^{-2})\,,
\end{equation}
where
\begin{equation}\label{eq:gradient-profile-coefficient}
 \begin{aligned}
 B={}&\frac{8\pi}{3}\int_0^\infty\dd s\,s^2\bigg[
 (k^2+k_+^2)\left(1-\frac{h+H}{2}\right)^2\\
 &\quad-4kk_+(1-h)(1-H)\bigg]\,.
 \end{aligned}
\end{equation}
For $g=g''=\epsilon=1$, the profiles give $B\simeq72.64>0$. This term therefore favours equal twists, in competition with the magnetic minimum. The function $D_0(d)$ contains the twist-independent scalar-gradient energy, including the isolated core contributions, $D_0(d)=2E_D^{\mathrm M}+O(d^{-2})$, where $E_D^{\mathrm M}$ is the scalar-gradient energy of one isolated monopole. The remaining $o(d^{-2})$ denotes corrections that vanish faster than $d^{-2}$. We choose not to evaluate the twist-independent and next-to-leading contributions, desiring only to make clear the $\sin^2\gamma_-$ contribution.

Using the leading magnetic and scalar-gradient terms gives the angular model
\begin{equation}\label{eq:leading-angular-competition}
 E_{\mathrm{ang}}^{(0)}=
 \frac{A}{d}(4C+6C^2+S^2)+\frac{B}{d^2}\sin^2\gamma_-\,.
\end{equation}
The magnetic contribution falls as $d^{-1}$, while the displayed gradient contribution falls as $d^{-2}$. Their angular competition becomes explicit on using $C^2+S^2=\cos^2\gamma_-$ to write
\begin{equation}\label{eq:angular-model-branches}
 E_{\mathrm{ang}}^{(0)}={}\frac{B}{d^2}+\frac{4A}{d}C
  +\left(\frac{6A}{d}-\frac{B}{d^2}\right)C^2+\left(\frac{A}{d}-\frac{B}{d^2}\right)S^2\,.
\end{equation}
At fixed $C$, the allowed values satisfy $0\leq S^2\leq1-C^2$. For $d>B/A$, the last coefficient is positive and favours $S=0$, represented by the opposite-twist branch $\gamma_+=0$. For $d<B/A$, $C^2+S^2=1$ is favoured, represented by the equal-twist branch $\gamma_-=0$. 

This angular model gives a qualitative explanation of reorientation towards opposite twists in the fully gauged theory. At large separation the preferred magnetic orientation approaches $\gamma_+=0$, $|\gamma_-|\simeq0.608\pi$. The fitted dynamical channel lies closer to $|\gamma_-|\simeq\pi/2$, and its location varies with separation. We suggest that field deformation and radiation accounts for this difference between the dynamical channel and the static magnetic minima.

The coefficients also clarify the parameter dependence. Changing $g''$ changes the magnetic weighting $A\propto g^{-2}+g''^{-2}$ and the profiles entering $B$. The charged scalar mass enters through the profiles used to construct the dumbbells. The very similar evolution at the two values of $\epsilon$ examined here are consistent with the dominant role of the magnetic energy.

\section{Conclusions}\label{sec:conclusions}

We have presented a dumbbell ansatz in the $\mathrm{SO}(3)\hf$-symmetric 2HDM, described by the separation $d$ and independent Higgs-family and weak twists, $\gamma_H$ and $\gamma_W$. The construction uses the individual monopole profiles and applies consistently to the global, electroweak-only and fully gauged theories. We have demonstrated the dynamical persistence of the isolated gauged monopoles and used the separation and two twists to characterise the principal features of the dumbbell evolution.

The simulations show that reorientation is central to the separation dynamics. Global configurations exhibit little angular evolution and retain much of the attractive, repulsive or stationary character set by their initial twists. Gauging the weak sector permits appreciable weak-twist evolution while preserving distinct separation responses across twist space. With both sectors gauged, the dumbbells dynamically approach a preferred region represented by approximately opposite twists, allowing initial repulsion to give way to contraction. This channel persists across the fully gauged parameter sets examined.

The numerical landscapes and analytic estimates provide a qualitative explanation of these results. The shell energies clarify the different angular behaviour in the global and electroweak-only theories. In the fully gauged theory, magnetic and scalar gradient energies favour different angular configurations, with their relative importance changing with separation. Fixed-twist separation slopes help interpret the initial motion, while angular reorientation, or magnetic field alignment, changes the subsequent separation response. The evolving fields also deform and radiate, so the static angular minima need not coincide with the measured dynamical channel. However, the qualitative agreement between the static energy landscapes and the simulated evolutions supports our dumbbell ansatz as a good description of the interacting defects.

The importance of internal orientation connects this work to the studies of electroweak dumbbells by Patel and Vachaspati, where a single relative twist changes the magnetic structure and annihilation pathway~\cite{PatelStructure,Patel2024}. The additional family sector in the 2HDM introduces a second independent twist. Comparing the global, partially gauged and fully gauged theories shows how compensation of the scalar winding changes the available reorientation channels and their influence on the pair evolution.

The coexistence of attraction, repulsion and reorientation motivates simulations of interacting defect populations within the model, which may change the qualitative dynamics inferred from the isolated pairs studied here. Studies of generalised electroweak phase transitions suggest the importance of interactions between neighbouring defects~\cite{Urrestilla2002}. The electroweak-only case we have considered, extended to possess a softly broken Higgs-family symmetry is a phenomenologically motivated extension to this work~\cite{Ferreira2023Soft}, given our findings of persistently repulsive pairs. The modified vacuum structure and long-range forces would require us to reassess the dynamics of these configurations; however, with a sufficiently small soft-breaking of the Higgs-family symmetry one may be able to construct long-lived interacting pairs. Finally, the magnetic relics found in electroweak dumbbell decay~\cite{Patel2024} and the helical fields generated during sphaleron decay~\cite{Copi_2008} motivate investigating primordial magnetic-field production from these 2HDM configurations, including the dependence of the field strength and helicity on the two twists.

\appendix
\section{Numerical Methods}\label{sec:appendix_numerical}

In this appendix we summarise the lattice formulation used to evolve the fields and the procedures for extracting the separation and twists.

\subsection{Lattice Gauge Theory}
\label{sec:numerical-lattice}

We discretise the gauge-invariant action on a cubic lattice, with the scalar multiplet defined at lattice sites and the gauge connections represented by group-valued link variables. Writing $D_i=\partial_i+\ii\mathcal A_i$, with $\mathcal A_i$ given by Eq.~\eqref{eq:covariant-derivative}, a forward link and the corresponding covariant difference can be written as
\begin{equation}\label{eq:appendix-links}
 \begin{aligned}
 U_i(\bm x)&=\exp[-\ii \Delta x\mathcal A_i(\bm x)]\,,\\
 (D_i\Phi)_{\bm x}&\simeq
 \frac{U_i^\dagger(\bm x)\Phi(\bm x+\Delta x\widehat e_i)-\Phi(\bm x)}{\Delta x}\,.
 \end{aligned}
\end{equation}
The link contains the weak, hypercharge and family factors present in the chosen theory. Traces of oriented products of four links around elementary squares give the Wilson plaquettes~\cite{PhysRevD.10.2445}, from which the gauge-field terms in the lattice action are constructed. Varying this discrete action gives the scalar and link updates, where we use the temporal gauge, $U_0=\mathbb I$. The discrete equivalents of Gauss constraints are satisfied by the initial conditions and are monitored during evolution.

The presented simulations use $512^3$ sites with $\Delta x=0.25$ and $\Delta t=0.05$, in the units of Sec.~\ref{sec:model}. Covariant Neumann conditions, $D_n\Phi=0$ and $F_{n\mu}=0$ for each active gauge sector, are imposed at the faces of the box. The evolutions presented in Sec.~\ref{sec:dynamics} extend to $t=40$, subject to the separation and tracking limits below.

We also evolved a large selection of configurations on $768^3$ grids with $\Delta x =0.25$ and $\Delta x = 0.167$. The attractive, repulsive and turnaround behaviour was unchanged within the imposed temporal cutoff.

\subsection{Dynamic Dumbbells}
\label{sec:numerical-dumbbells}

The monopole cores can have a nonzero scalar amplitude, so we locate them using the bilinears of Eq.~\eqref{eq:bilinears}. We track the two local minima of the gauge-invariant polarisation,
\begin{equation}\label{eq:appendix-core-locator}
 \begin{aligned}
 p^2(\bm x)&=\frac{R^aR^a}{(R^0)^2}
           =\frac{n^an^a}{(\Phi^\dagger\Phi)^2}\,,\\
 d(t)&=|\bm x_2(t)-\bm x_1(t)|\,.
 \end{aligned}
\end{equation}
Candidate minima are searched for within a short distance of the preceding core positions and refined with a three-point quadratic fit along each lattice direction. The original monopole and antimonopole labels are retained. Diagnostics are evaluated every ten updates, corresponding to $\Delta t=0.5$. Evolution is stopped when $d\leq5$, the tracked pair approaches the boundary stopping margin, or tracking is lost.

At each sampled time, the measured core positions determine the midpoint and ordered separation axis of a trial dumbbell. We hold this geometry fixed while fitting the twists of the ansatz in Sec.~\ref{sec:ansatz}. The fit uses capsule-shaped windows surrounding the segment between the cores, with radii $r_{\mathrm{fit}}=6$ and $10$ treated independently. The two fitting radii  were found to give generally consistent measures. Points within distance $1$ of either core are excluded, together with points of small scalar norm or bilinear polarisation $p<0.05$. We sample every fourth lattice site along a spatial direction and retain at most $192$ sites per window. Spatial derivatives and plaquettes still use the native lattice spacing. A smooth weight $w=\{1+\cos[\pi d_{\mathrm{seg}}/r_{\mathrm{fit}}]\}/2$ decreases to zero at the edge, where $d_{\mathrm{seg}}$ is the shortest distance from the sampling point to the core segment.

For a gauged sector we fit its Higgs-projected magnetic field,
\begin{equation}\label{eq:appendix-projected-magnetic}
 \begin{aligned}
 b_{W,i}&=\widehat n^a B_{W,i}^a\,,\qquad
 b_{V,i}=\widehat R^a B_{V,i}^a\,,\\
 B_{s,i}^a&=\frac{\operatorname{Im}\operatorname{Tr}
        (\sigma^a\mathcal C_{s,jk})}{g_s {\Delta x}^2}\,,\quad s=W,V\,.
 \end{aligned}
\end{equation}
Here $(i,j,k)$ is cyclic, $g_W=g$, $g_V=g''$, and $\mathcal C_{s,jk}$ is the average of the four oriented plaquettes in the $jk$ plane based at the sample site, constructed from the backward links $U_i^\dagger$. The unit bilinear and curvature transform in the same adjoint representation, so their contraction is gauge invariant. We apply the same operator to the evolved and trial configurations, projecting each field onto its own Higgs direction.

The free gauged angles minimise the normalised magnetic mismatch,
\begin{equation}\label{eq:appendix-magnetic-fit}
 \mathcal L_{\mathrm{fit}}(\bm\gamma)=\frac{1}{N_B}
 \sum_{s\in\mathcal M}
 \frac{\displaystyle\sum_n w_n
   |\bm b_{s,n}^{\mathrm{evol}}-
     \bm b_{s,n}^{\mathrm{ans}}(\bm\gamma)|^2}
 {\displaystyle\mathcal W\sigma_s^2}\,,
\end{equation}
where $\bm\gamma=(\gamma_H,\gamma_W)$, $\mathcal W=\sum_nw_n$, and $N_B$ is the number of active magnetic channels in $\mathcal M$. Each channel scale $\sigma_s$ is the larger of its measured weighted RMS amplitude and one tenth of the largest trial RMS on the coarse angular grid. It is held fixed during minimisation, giving the normalised channels equal weight. The search uses twelve grid values per free angle, followed by up to four refinements.

For an ungauged sector we instead fit the corresponding unit bilinear to its ansatz direction, weighted by $w$ times the squared bilinear amplitude. Its sinusoidal dependence on the sector twist permits analytic minimisation. Both global twists are obtained this way. In the electroweak-only theory, $\gamma_H$ is first obtained from $\widehat{\bm R}$ and held fixed while the weak magnetic channel is fitted for $\gamma_W$. The fully gauged theory uses both magnetic channels jointly.

The fits at successive times are independent. The displayed histories in Fig.~\ref{fig:dyn-twists} use $r_{\mathrm{fit}}=6$. The extracted angles describe agreement with the selected observables, while the evolving fields remain free to deform away from the ansatz.

For a representative fully gauged history, with $g=g''=\epsilon=1$, $d_0=20$ and initial twists $(\gamma_H, \gamma_W) = (0,0)$, the 81 fitted samples displayed median normalised joint RMS residuals $\sqrt{\mathcal{L}_{\rm fit}}$ of $0.047$ and $0.057$ for $r_{\rm fit}=6 \text{ and } 10$, with maxima $0.108$ and $0.131$, respectively. The paired angular difference $\sqrt{(\delta\gamma_H^2 + \delta\gamma_W^2)/2}$ between the two fitting windows displayed a median of $0.014\pi$ and a maximum of $0.047\pi$. These values are representative of the fitting residuals and the agreement between windows across the entire simulation campaign.

\bibliographystyle{apsrev4-2}
\bibliography{references}

@article{Saurabh_2017,
   title={Monopole-antimonopole interaction potential},
   volume={96},
   pages={103536},
   ISSN={2470-0029},
   url={http://dx.doi.org/10.1103/PhysRevD.96.103536},
   DOI={10.1103/physrevd.96.103536},
   number={10},
   journal={Physical Review D},
   publisher={American Physical Society (APS)},
   author={Saurabh, Ayush and Vachaspati, Tanmay},
   year={2017},
   month=Nov }

@article{Vachaspati_2016,
   title={Monopole-antimonopole scattering},
   volume={93},
   pages={045008},
   ISSN={2470-0029},
   url={http://dx.doi.org/10.1103/PhysRevD.93.045008},
   DOI={10.1103/physrevd.93.045008},
   number={4},
   journal={Physical Review D},
   publisher={American Physical Society (APS)},
   author={Vachaspati, Tanmay},
   year={2016},
   month=Feb }

@article{Eto_2020,
   title={Topological Nambu monopole in two Higgs doublet models},
   volume={802},
   ISSN={0370-2693},
   url={http://dx.doi.org/10.1016/j.physletb.2020.135220},
   DOI={10.1016/j.physletb.2020.135220},
   journal={Physics Letters B},
   publisher={Elsevier BV},
   author={Eto, Minoru and Hamada, Yu and Kurachi, Masafumi and Nitta, Muneto},
   year={2020},
   month=Mar, pages={135220} }

@misc{battye2026hopffibrationmonopolesstandard,
      title={Hopf Fibration and Monopoles in the Standard Model}, 
      author={Richard A. Battye},
      year={2026},
      eprint={2611.37498},
      archivePrefix={arXiv},
      primaryClass={hep-ph},
      url={https://arxiv.org/abs/2611.37498}, 
}

@article{Copi_2008,
   title={Helical Magnetic Fields from Sphaleron Decay and Baryogenesis},
   volume={101},
   pages={171302},
   ISSN={1079-7114},
   url={http://dx.doi.org/10.1103/PhysRevLett.101.171302},
   DOI={10.1103/physrevlett.101.171302},
   number={17},
   journal={Physical Review Letters},
   publisher={American Physical Society (APS)},
   author={Copi, Craig J. and Ferrer, Francesc and Vachaspati, Tanmay and Achúcarro, Ana},
   year={2008},
   month=Oct }

@article{PhysRevD.10.2445,
  title = {Confinement of quarks},
  author = {Wilson, Kenneth G.},
  journal = {Phys. Rev. D},
  volume = {10},
  issue = {8},
  pages = {2445--2459},
  numpages = {0},
  year = {1974},
  month = {Oct},
  publisher = {American Physical Society},
  doi = {10.1103/PhysRevD.10.2445},
  url = {https://link.aps.org/doi/10.1103/PhysRevD.10.2445}
}

@article{branco2012theory,
   title={Theory and phenomenology of two-Higgs-doublet models},
   volume={516},
   ISSN={0370-1573},
   url={http://dx.doi.org/10.1016/j.physrep.2012.02.002},
   DOI={10.1016/j.physrep.2012.02.002},
   number={1-2},
   journal={Physics Reports},
   publisher={Elsevier BV},
   author={Branco, G.C. and Ferreira, P.M. and Lavoura, L. and Rebelo, M.N. and Sher, Marc and Silva, João P.},
   year={2012},
   month=Jul, pages={1–102} }

@article{Kibble_1976,
doi = {10.1088/0305-4470/9/8/029},
url = {https://doi.org/10.1088/0305-4470/9/8/029},
year = {1976},
month = {aug},
publisher = {},
volume = {9},
number = {8},
pages = {1387},
author = {T W B Kibble},
title = {Topology of cosmic domains and strings},
journal = {J. Phys. A}
}

@inbook{vilenkin2000cosmic3,
    author = "Vilenkin, A. and Shellard, E. P. S.",
    title = "{Cosmic Strings and Other Topological Defects}",
    isbn = "978-0-521-65476-0",
    publisher = "Cambridge University Press",
    month = "7",
    year = "2000",
    pages = {55-76}
}

@article{hopffibration,
    author = "Battye, R. A. and Cotterill, S. J.",
    title = "{Spontaneous Hopf Fibration in the Two-Higgs-Doublet Model}",
    eprint = "2401.06567",
    archivePrefix = "arXiv",
    primaryClass = "hep-ph",
    doi = "10.1103/PhysRevLett.132.061601",
    journal = "Phys. Rev. Lett.",
    volume = "132",
    number = "6",
    pages = "061601",
    year = "2024"
}

@article{globalmonopoles,
	title={Global monopoles in the two-Higgs-doublet-model},
	volume={844},
	ISSN={0370-2693},
	url={http://dx.doi.org/10.1016/j.physletb.2023.138091},
	DOI={10.1016/j.physletb.2023.138091},
	journal={Phys. Lett. B},
	publisher={Elsevier BV},
	author={Battye, Richard A. and Cotterill, Steven J. and Viatic, Dominic G.},
	year={2023},
	month=sep, pages={138091} }

@article{battye2011vacuum,
  title={Vacuum topology of the two Higgs doublet model},
  author={Battye, Richard A and Brawn, Gary D and Pilaftsis, Apostolos},
  journal = {JHEP},
  volume={08},
  pages={020},
  year={2011},
  publisher={Springer},
  doi = {10.1007/JHEP08(2011)020},
  number = {2011}
}

@article{NAMBU1977505,
title = {String-like configurations in the Weinberg-Salam theory},
journal = {Nucl. Phys. B},
volume = {130},
number = {3},
pages = {505-515},
year = {1977},
issn = {0550-3213},
doi = {10.1016/0550-3213(77)90252-8},
url = {https://www.sciencedirect.com/science/article/pii/0550321377902528},
author = {Y. Nambu}
}

@article{PatelStructure,
  title = {Structure of electroweak dumbbells},
  author = {Patel, Teerthal and Vachaspati, Tanmay},
  journal = {Phys. Rev. D},
  volume = {107},
  issue = {9},
  pages = {093010},
  numpages = {10},
  year = {2023},
  month = {May},
  publisher = {American Physical Society},
  doi = {10.1103/PhysRevD.107.093010},
  url = {https://link.aps.org/doi/10.1103/PhysRevD.107.093010}
}

@article{Patel2024,
    author  = {Patel, Teerthal and Vachaspati, Tanmay},
    title   = {Annihilation of electroweak dumbbells},
    journal = {JHEP},
    volume  = {02},
    pages   = {164},
    year    = {2024},
    doi     = {10.1007/JHEP02(2024)164},
  number = {2024}
}

@article{Maniatis2006,
    author  = {Maniatis, M. and von Manteuffel, A. and Nachtmann, O. and Nagel, F.},
    title   = {Stability and symmetry breaking in the general two-Higgs-doublet model},
    journal = {Eur. Phys. J. C},
    volume  = {48},
    number  = {3},
    pages   = {805--823},
    year    = {2006},
    doi     = {10.1140/epjc/s10052-006-0016-6}
}

@article{battye2021simulations,
  title={Simulations of domain walls in two Higgs doublet models},
  author={Battye, Richard A and Pilaftsis, Apostolos and Viatic, Dominic G},
  journal = {JHEP},
  volume={01},
  pages={105},
  year={2021},
  publisher={Springer},
  doi = {10.1007/JHEP01(2021)105},
  number = {2021}
}

@article{eto2018non,
  title={Non-Abelian strings and domain walls in two Higgs doublet models},
  author={Eto, Minoru and Kurachi, Masafumi and Nitta, Muneto},
  journal = {JHEP},
  volume={08},
  pages={195},
  year={2018},
  publisher={Springer},
  doi = {10.1007/JHEP08(2018)195},
  number = {2018}
}

@article{GuthInflation,
  title = {Inflationary universe: A possible solution to the horizon and flatness problems},
  author = {Guth, Alan H.},
  journal = {Phys. Rev. D},
  volume = {23},
  issue = {2},
  pages = {347--356},
  numpages = {0},
  year = {1981},
  month = {Jan},
  publisher = {American Physical Society},
  doi = {10.1103/PhysRevD.23.347},
  url = {https://link.aps.org/doi/10.1103/PhysRevD.23.347}
}

@article{bilinearfieldformalism,
  title = {Minkowski space structure of the Higgs potential in the two-Higgs-doublet model},
  author = {Ivanov, I. P.},
  journal = {Phys. Rev. D},
  volume = {75},
  issue = {3},
  pages = {035001},
  numpages = {20},
  year = {2007},
  month = {Feb},
  publisher = {American Physical Society},
  doi = {10.1103/PhysRevD.75.035001},
  url = {https://link.aps.org/doi/10.1103/PhysRevD.75.035001}
}

@article{bilinearfieldformalism2,
  title = {$CP$ violation conditions in $N$-Higgs-doublet potentials},
  author = {Nishi, C. C.},
  journal = {Phys. Rev. D},
  volume = {74},
  issue = {3},
  pages = {036003},
  numpages = {16},
  year = {2006},
  month = {Aug},
  publisher = {American Physical Society},
  doi = {10.1103/PhysRevD.74.036003},
  url = {https://link.aps.org/doi/10.1103/PhysRevD.74.036003}
}

@article{tHooft1974,
  author = {{'t Hooft}, G.},
  title = {Magnetic monopoles in unified gauge theories},
  journal = {Nucl. Phys. B},
  volume = {79},
  pages = {276--284},
  year = {1974},
  doi = {10.1016/0550-3213(74)90486-6}
}

@article{Polyakov1974,
  author = {Polyakov, A. M.},
  title = {Particle spectrum in quantum field theory},
  journal = {JETP Lett.},
  volume = {20},
  pages = {194--195},
  year = {1974}
}

@article{KlinkhamerManton1984,
  author = {Klinkhamer, F. R. and Manton, N. S.},
  title = {A saddle-point solution in the {Weinberg--Salam} theory},
  journal = {Phys. Rev. D},
  volume = {30},
  pages = {2212},
  year = {1984},
  doi = {10.1103/PhysRevD.30.2212}
}

@article{p1sq-38cc,
  title = {Complete classification of domain wall solutions in the ${\mathbb{Z}}_{2}$-symmetric 2HDM},
  author = {Battye, Richard A. and Cotterill, Steven J. and Thomasson, Adam K.},
  journal = {Phys. Rev. D},
  volume = {112},
  issue = {11},
  pages = {115015},
  numpages = {26},
  year = {2025},
  month = {Dec},
  publisher = {American Physical Society},
  doi = {10.1103/p1sq-38cc},
  url = {https://link.aps.org/doi/10.1103/p1sq-38cc}
}

@article{Urrestilla2002,
  author = {Urrestilla, Jon and Ach{\'u}carro, Ana and Borrill, Julian and Liddle, Andrew R.},
  title = {The evolution and persistence of dumbbells},
  journal = {JHEP},
  volume = {08},
  number = {2002},
  pages = {033},
  year = {2002},
  doi = {10.1088/1126-6708/2002/08/033},
  eprint = {hep-ph/0106282},
  archivePrefix = {arXiv}
}

@article{Ferreira2023Soft,
  author = {Ferreira, P. M. and Grzadkowski, B. and Ogreid, O. M. and Osland, P.},
  title = {Softly broken symmetries in the {2HDM} -- an invariant formulation},
  journal = {JHEP},
  volume = {01},
  number = {2023},
  pages = {143},
  year = {2023},
  doi = {10.1007/JHEP01(2023)143},
  eprint = {2209.00152},
  archivePrefix = {arXiv},
  primaryClass = {hep-ph}
}

@article{10.1093/ptep/ptac097,
    author = "Workman, R. L. and Others",
    collaboration = "Particle Data Group",
    title = "{Review of Particle Physics}",
    doi = "10.1093/ptep/ptac097",
    journal = "PTEP",
    volume = "2022",
    pages = "083C01",
    year = "2022"
}

\end{document}